\documentclass[11pt,a4paper]{article}
\pdfoutput=1

\usepackage{jheppub} %
\usepackage{graphicx}
\usepackage[english]{babel}
\usepackage[dvipsnames]{xcolor}                       %
\usepackage{cleveref}                               %
\usepackage{float} 									%
\usepackage{siunitx}                                %
\usepackage{xparse}                                 %
\usepackage{bm}                                     %
\usepackage{amsmath}                                %
\usepackage{tikz}                                   %
\usepackage{tensor}                                 %
\usepackage{comment}
\usepackage{placeins}                               %
\usepackage{cancel}

\usepackage{todonotes}
\presetkeys{todonotes}{inline}{}

\renewenvironment{align}{
    \begin{equation}
    \begin{aligned}
}{
    \end{aligned}
    \end{equation}
    \ignorespacesafterend
}

\crefname{figure}{figure}{figures}
\Crefname{figure}{Figure}{Figures}
\crefname{equation}{}{eqs.}
\Crefname{equation}{Eq.}{Eqs.}
\crefname{section}{section}{sections}
\Crefname{section}{Section}{Sections}

\usepackage{aliascnt}
\newaliascnt{appsec}{section}
\aliascntresetthe{appsec}
\crefname{appsec}{appendix}{appendices}
\Crefname{appsec}{Appendix}{Appendices}
\hypersetup{
    colorlinks,
    linkcolor={blue},
    citecolor={blue},
    urlcolor={blue}
}

\usepackage{parskip}				%
\usepackage{hyperref}                               %

\renewcommand*{\d}{\, \mathrm{d}}      %

\newcommand{\lp}{\left(}
\newcommand{\rp}{\right)}
\newcommand{\lsb}{\left[}
\newcommand{\rsb}{\right]}

\renewcommand{\Re}{\operatorname{Re}}
\renewcommand{\Im}{\operatorname{Im}}
\newcommand{\qq}[1]{\quad\text{#1}\quad}

\newcommand{\abs}[1]{\left| #1 \right|}
\NewDocumentCommand\dv{m+g}{%
  \IfNoValueTF{#2}
    {\frac{\d}{\d {#1}}}
    {\frac{\d {#1}}{\d {#2}}}%
}
\NewDocumentCommand\pdv{m+g}{%
  \IfNoValueTF{#2}
    {\frac{\partial}{\partial {#1}}}
    {\frac{\partial {#1}}{\partial {#2}}}%
}
\NewDocumentCommand\vdv{m+g}{%
  \IfNoValueTF{#2}
    {\frac{\delta}{\delta {#1}}}
    {\frac{\delta {#1}}{\delta {#2}}}%
}

\makeatletter
\newcommand*{\eval}[1][\bigg]{%
   \if\relax\detokenize{#1}\relax
      \def\next{\mathclose|}%
   \else
      \def\next{\csname\expandafter\@gobble\string#1r\endcsname|}%
   \fi
   \next
}
\makeatother

\newcommand{\calA}{\mathcal{A}}
\newcommand{\calB}{\mathcal{B}}

\newcommand{\calD}{\mathcal{D}}
\newcommand{\calE}{\mathcal{E}}

\newcommand{\calH}{\mathcal{H}}

\newcommand{\calJ}{\mathcal{J}}

\newcommand{\calL}{\mathcal{L}}
\newcommand{\calM}{\mathcal{M}}

\newcommand{\calP}{\mathcal{P}}

\newcommand{\bcalE}{\bm{\mathcal{E}}}
\newcommand{\bcalD}{\bm{\mathcal{D}}}
\newcommand{\bcalH}{\bm{\mathcal{H}}}

\newcommand{\bcalM}{\bm{\mathcal{M}}}
\newcommand{\bcalP}{\bm{\mathcal{P}}}

\newcommand{\first}{^{(1)}}

\definecolor{clcolor}{RGB}{0,128,128}

\begin{document}
\title{Holographic electrodynamics: surface plasmon polaritons}

\author[a]{U.~Gran,}
\author[a,b]{E.~Nilsson}

\affiliation[a]{Department of Physics and Astronomy,
Chalmers University of Technology\\
SE-412 96 G\"{o}teborg,
Sweden}
\affiliation[b]{CPHT, CNRS, École polytechnique, Institut Polytechnique de Paris, 91120 Palaiseau, France}

\emailAdd{ulf.gran@chalmers.se}
\emailAdd{eric.nilsson@polytechnique.edu}

\date{\today}

\abstract{
We present a systematic and unified formulation of electrodynamics in holographic models of strongly correlated systems by promoting the boundary gauge field to a dynamical degree of freedom and imposing Maxwell's equations through mixed boundary conditions. 
In addition, we derive general expressions for the polarization and magnetization directly from the bulk theory, allowing the macroscopic electromagnetic fields to be computed without assuming vanishing magnetization. 
This provides a practical framework for studying electromagnetic response and more general electromagnetic setups in holographic systems.
As an application we study surface plasmon polaritons at the interface between a dielectric and a holographic strange metal. Using the reflection coefficient as the relevant response function, we determine the dispersion and damping of the surface modes. 
We find a surface plasmon whose damping grows with the coupling strength, mirroring that of the bulk plasmon and reflecting the incoherent nature of holographic strange metals.
}

\maketitle

\section{Introduction}
\label{sec:intro}
The strange metal phase --- the non-superconducting state of many high-temperature superconductors --- exhibits transport and spectroscopic properties, such as $T$-linear resistivity~\cite{bruin_similarity_2013}, that defy conventional Fermi liquid theory. These properties have been argued to stem from correlations strong enough to destroy the quasiparticles altogether, seen experimentally as a significant broadening of the usually sharp quasiparticle peaks~\cite{phillips_stranger_2022}. Many traditional methods in condensed matter physics, which rely on long-lived quasiparticles, are therefore of limited use. 
In particular, the theoretical description of collective charge excitations is complicated, since in conventional metals plasmons arise as coherent oscillations of well-defined quasiparticles interacting via the long-range Coulomb force, while in strange metals both the microscopic degrees of freedom and the mechanism of collective charge oscillations are unclear.

Recent advances in momentum-resolved electron energy-loss spectroscopy (M-EELS) have made it possible to probe the dynamical charge response of strange metals with high energy and momentum resolution~\cite{vig_measurement_2017}. Experiments on cuprate materials reveal plasmonic excitations that are strongly damped even at small momentum and display anomalous line shapes not captured by conventional Fermi liquid theory~\cite{mitrano_anomalous_2018,husain_charge_2020,guo_conformally_2024,vries_comparative_2025,vries_reexamining_2026}. Since M-EELS is inherently a surface-sensitive probe, it couples not only to bulk plasmons but also to surface collective modes~\cite{boyd_probing_2022,husain_charge_2020}.

A possible route to modeling strange metallic behavior has emerged from Yukawa-SYK models, which capture non-Fermi liquid dynamics in a solvable large-$N$ limit and reproduce several key phenomenological features of strange metals~\cite{li_strange_2024,patel_universal_2023}. Their solvability relies on closed, self-consistent equations for Green's functions and self-energies, which is lost once long-range Coulomb interactions and finite-momentum collective excitations are introduced~\cite{wang_collective_2023}. Since plasmons are intrinsically finite-momentum phenomena governed by long-range electrodynamics, a complementary, self-consistent framework is needed.

Holographic duality provides such a framework~\cite{zaanen_holographic_2015,hartnoll_holographic_2018}, where the long-range Coulomb interaction may be implemented through a choice of boundary conditions. The bulk plasmon response has been studied previously within holography, first in~\cite{gran_holographic_2018,gran_plasmons_2020,gran_exotic_2019} and later expanded upon by~\cite{mauri_screening_2019, romero-bermudez_anomalous_2019,baggioli_holographic_2019}, with the prominent feature being significant damping even at zero momentum. This has been argued to be due to a quantum critical continuum, instead of the typical Lindhard continuum into which the plasmon can decay at nonzero momenta~\cite{romero-bermudez_anomalous_2019} (see also the recent paper~\cite{ismailov_plasmons_2026}, which features both). 
Progress towards more realistic models was recently made in~\cite{van_den_eede_plasmons_2024}, where the Gubser-Rocha model was used to make quantitative predictions for a layered strange metal. However, the role of surfaces has not yet been addressed in holographic models. 
Surface plasmon polaritons (SPPs) are hybrid modes localized at the interface between a conductor and a dielectric, arising from the coupling of collective charge oscillations to electromagnetic radiation~\cite{maier_plasmonics_2007}. Modeling such modes requires not only the density response but the full electromagnetic response of the medium, including polarization and magnetization effects, as well as consistent boundary conditions at the interface.

The purpose of this paper is twofold. First, we formulate a general framework for dynamical electromagnetism in holographic models: we derive general expressions for the polarization and magnetization directly from the bulk theory, allowing the dielectric function and magnetic permeability to be computed without assuming vanishing magnetization. 
We also elucidate how to self-consistently include a coupling, as well as an explicit speed of light, as is needed for retardation effects.
Second, we apply this framework to study surface plasmon polaritons in a holographic strange metal. We construct the dynamical boundary conditions that implement Maxwell's equations on the boundary and identify the reflection coefficient as the natural response function governing surface excitations. 
The poles of this reflection coefficient determine the SPP dispersion relation, while its structure at general frequency and momentum connects directly to experimentally accessible observables. 
We find that holographic strange metals support a surface plasmon that becomes strongly damped as the coupling grows, mirroring the damping of the bulk plasmon and originating in the same incoherent part of the response.

The paper is organized as follows. In \cref{sec:holography} we review and develop the general formalism for dynamical boundary electromagnetism in holographic models, including the extraction of polarization and magnetization and the computation of dielectric functions. In~\cref{sec:spps} we apply this framework to surface plasmon polaritons, formulate the reflection coefficient as the appropriate response function, and present numerical results for representative holographic models. \Cref{sec:discussion} contains a discussion and outlook. We use natural units, $\hbar = c = k_B = 1$, unless otherwise stated.

\section{Boundary electrodynamics in holographic models}
\label{sec:holography}

The key technical ingredient required to describe plasmonic excitations holographically is the implementation of dynamical electromagnetism on the boundary. Standard holographic computations of current correlation functions use Dirichlet boundary conditions for the bulk gauge field, corresponding to a fixed external source for a global $U(1)$ current. While sufficient for computing transport coefficients such as the conductivity, this prescription does not incorporate dynamical photons and therefore omits the long-range Coulomb interaction. This distinction is crucial for finite-momentum phenomena such as plasmons and surface plasmon polaritons.

In this section, we review and extend the construction of dynamical boundary conditions that introduce the long-range Coulomb interaction into the boundary theory. Since these modes arise from the interplay between charge fluctuations and the electromagnetic field itself, one must promote the boundary gauge field to a dynamical degree of freedom and impose Maxwell's equations self-consistently in the boundary theory. From the perspective of holography, this implementation of dynamical electromagnetism amounts to a modification of the boundary conditions of the bulk gauge field.

The following discussion applies generally to any action with a bulk $U(1)$ gauge field $A$ ($F = \d A$), but we focus for concreteness on Einstein-Maxwell-Dilaton theories in AdS${_5}$ of the form
\begin{equation}
     S = \frac{1}{2\kappa^2} \int \d^5x \, \sqrt{-g} \lsb R - \frac{Z(\phi)}{4}F_{\mu\nu}F^{\mu\nu} - 12 (\partial \phi)^2 - V(\phi)\rsb\,.
     \label{eq:S}
\end{equation}
The bulk fields are thus all dimensionless, $[g_{\mu\nu}] = [A_\mu] = [\phi] = 1$, while the prefactor $[\kappa^2] = L^3$.

We consider two specific models in this paper: the Reissner-Nordstr{\"o}m (RN) model, for which $\phi = 0$, such that $Z(0) = 1$ and $V(0) = 2 \Lambda$, and the Gubser-Rocha (GR) model~\cite{gubser_peculiar_2010}, where $Z(\phi) = e^{4 \phi}$ and $V(\phi) = \frac{\Lambda}{6}\lp 8 e^{2\phi}+4 e^{-4 \phi} \rp$. The former is the simplest holographic model of finite density matter, whereas the additional scalar field in the latter remedies the non-vanishing ground state entropy of the RN model, and can give rise to a $T$-linear resistivity~\cite{balm_t-linear_2023}. The negative cosmological constant is in both cases given by ${\Lambda = -6/L^2}$, where $L$ is the AdS length scale.
The background solutions of both models consist of charged black hole geometries, tuned by a single parameter $Q$, where we characterize the background geometries by the ratio $Q/T$, with $T$ the temperature. 
As $Q/T \to \infty$ the geometries approach extremality and develop increasingly large near-horizon regions controlled by AdS$_2$-like infrared scaling, whereas $Q/T = 0$ corresponds to a neutral, AdS-Schwarzschild black hole. The background geometries and their thermodynamics are detailed in \cref{app:bg_sols}.

\subsection{Extracting boundary correlation functions}
We begin by reviewing the canonical approach of computing boundary current-current correlation functions holographically, in a language conducive to our discussion of dynamical electromagnetism below. Upon partial integration, the bulk action \cref{eq:S} reduces to a pure boundary term on-shell. The $U(1)$-term takes the form
\begin{equation}
    S^*_{U(1)} = -\frac{1}{4\kappa^2}\oint_{\partial\text{AdS}} \d^{4}x \sqrt{-\gamma}\, A_\mu n_\nu Z(\phi) F^{\nu \mu}\,,
    \label{eq:PI_EM_action}
\end{equation}
where $n_\mu$ is an outward facing normal vector and $\gamma_{\mu\nu} = g_{\mu\nu} - n_\mu n_\nu$ is the induced metric on the boundary. For simplicity we assume that any divergences have been dealt with by renormalization; see \cref{app:renormalization} for the specific procedure for the models studied here. We define the bulk vector
\begin{equation}
    J^\mu = \frac{1}{2\kappa^2}\sqrt{-\gamma} \, n_\nu Z(\phi) F^{\mu\nu} \quad (+ \text{ counterterms})\,,
    \label{eq:J_bulk}
\end{equation}
where $\gamma_{\mu\nu}$ and $n_\mu$ are the induced metric and normal vector at a given hypersurface at constant radius $r$. The boundary gauge field $\mathcal{A}_\mu$ and current $\mathcal{J}^\mu$ may then be identified as\footnote{Here, and throughout the rest of the text, we take $\mathcal{J}^\mu$ as shorthand for $\langle\mathcal{J}^\mu\rangle$. For clarity, we distinguish boundary fields by calligraphic letters throughout this paper.}
\begin{equation}
    \mathcal{A}_\mu = \lim_{r \to 0} e^{-1} A_\mu\,, \qquad
    \mathcal{J}^\mu = \lim_{r \to 0} e J^\mu\,,
    \label{eq:bdy_identification}
\end{equation}
where $r = 0$ defines the conformal boundary of the bulk AdS spacetime.
The parameter $e$ encodes the relative coupling strength of bulk and boundary electromagnetism, while also endowing the boundary fields with their canonical dimensions: with $[e]=L$, one obtains $[\mathcal{A}_\mu] = L^{-1}$ and $[\mathcal{J}^\mu] = L^{-3}$ as expected.
Importantly, by introducing the coupling in this manner one obtains a consistent definition of the dielectric function, as we show in \cref{subsec:coupling} below.

As a consequence of the AdS$_5$ geometry, we must pick a specific renormalization scheme, here chosen such that the near-boundary ($r \to 0$) expansion of the bulk gauge field becomes
\begin{equation}
    \label{eq:near_bdy_exp_A} A_\mu = e \mathcal{A}_\mu + \frac{1}{2e}\eta_{\mu\nu}\mathcal{J}^\nu  r^{2} + \dots \,,
\end{equation}
such that the current is identified with the subleading part of the gauge field. 
We refer the reader to \cref{app:renormalization} for details.
After including the appropriate boundary counterterms, the entire on-shell action in the $U(1)$ sector \cref{eq:PI_EM_action} takes the general form
\begin{equation}
    S^*_{U(1)} = \frac{1}{2}\oint_{\partial\text{AdS}} \d^{4}x \, (e \mathcal{A}_\alpha) (e^{-1} \mathcal{J}^\alpha ) = \frac{1}{2}\oint_{\partial\text{AdS}} \d^{4}x \, \mathcal{A}_\alpha \mathcal{J}^\alpha\,,
    \label{eq:onshell_AJ_term}
\end{equation}
where we split the bulk indices as $\mu = \{ \alpha, r \}$ and used $\mathcal{J}^r = 0$.\footnote{This follows from the antisymmetry of $F^{\mu\nu}$ and the fact that the normal vector $n_\mu$ points along the radial direction.}
This contribution to the total on-shell action vanishes for homogeneous Dirichlet boundary conditions $(A_\mu = 0)$ at $r=0$, resulting in a well-defined variational Dirichlet problem from the bulk point of view. \Cref{eq:onshell_AJ_term} also highlights that, from the boundary point of view, the coupling $e$ can in principle be tuned arbitrarily.

\begin{figure}[t]
    \centering
    \includegraphics{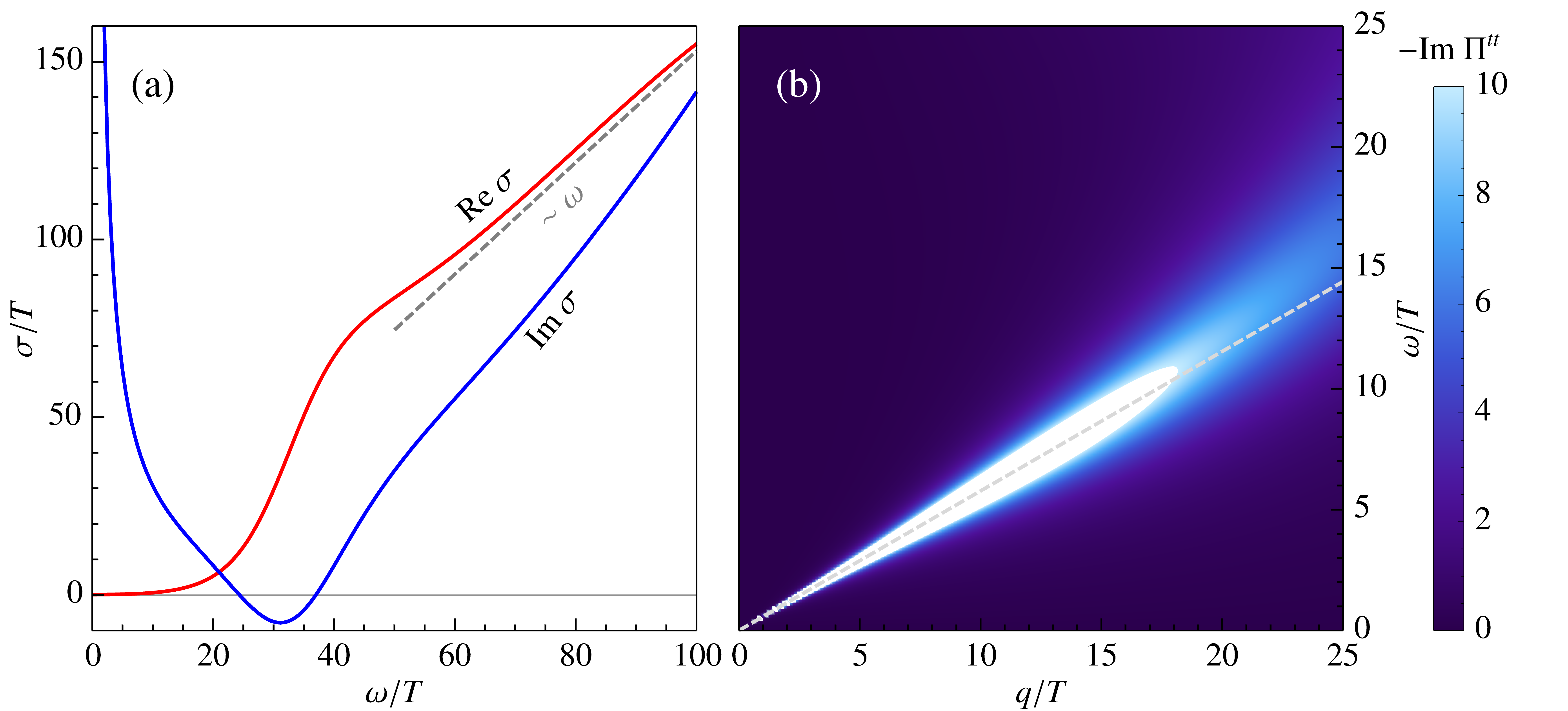}
    \caption{\textbf{(a)}: Optical conductivity $\sigma(\omega)$.
    In AdS${_5}$, it asymptotes to the conformal UV scaling ${\Re \sigma \sim \omega}$ (dashed line) at large frequencies.
    \textbf{(b)}: 
    Imaginary part of the density response function $\Pi^{tt}(\omega,q)$ as obtained with standard Dirichlet boundary conditions, which displays a sound mode. 
    The zero-temperature dispersion \cref{eq:zero_sound} is shown as a dashed line. }
    \label{fig:no_DT}
\end{figure}

To compute correlation functions in the dual field theory, we deform the action with a source-operator term, which defines a generating functional as
\begin{equation}
    Z_{QFT}[\mathcal{A}_\alpha] = \int \mathcal{D} \Phi\,  e^{i S'_{QFT} [\Phi, \mathcal{A}_\alpha]}\,,  \quad S'_{QFT}[\Phi, \mathcal{A}_\alpha] = S_{QFT} [\Phi] + \int \d^4 x \, \mathcal{A}_\alpha \mathcal{J}^\alpha[\Phi] \,,
    \label{eq:Z_QFT}
\end{equation}
where $\Phi$ denotes the degrees of freedom of the theory and $S_{QFT} [\Phi]$ is the original, undeformed action. The resulting energy functional $W[\mathcal{A}_\alpha] = -i\ln Z_{QFT}[\mathcal A_\alpha]$ generates the connected $n$-point functions, and in particular
\begin{equation}
    \langle \mathcal{J}^\alpha \rangle _{\mathcal{A}} = \frac{\delta W}{\delta \mathcal{A}_\alpha} \quad \lp \text{and} \quad \frac{\delta W}{\delta \langle \mathcal{J}^\alpha \rangle _{\mathcal{A}}} \equiv 0 \rp \,.
    \label{eq:W_derivatives}
\end{equation}
By the equality of partition functions on the two sides of the duality, in the large-$N$ limit $W[\mathcal{A}_\alpha] = S^*[\mathcal{A}_\alpha] = \frac{1}{2}\oint_{\partial\text{AdS}} \d^{4}x \, \mathcal{A}_\alpha \mathcal{J}^\alpha + \dots$.
To determine higher $n$-point functions from $W[\mathcal{A}_\alpha]$, the bulk equations of motion are linearized around a background solution,
\begin{equation}
    \{g_{\mu\nu}, A_\mu, \phi \} \to \{\Bar{g}_{\mu\nu}, \Bar{A}_\mu, \bar{\phi} \} + \{\delta g_{\mu\nu}, \delta A_\mu, \delta \phi \}\,,
\end{equation}
and solved with a suitable choice of boundary conditions for the fluctuations $\{\delta g_{\mu\nu}, \delta A_\mu, \delta \phi \}$. 
Setting infalling boundary conditions at the horizon, together with inhomogeneous Dirichlet boundary conditions in the gauge sector, gives the boundary retarded Green's function\footnote{A full Schwinger-Keldysh treatment is technically needed to define the retarded Green's function from a variation in Lorentzian signature, but the infalling boundary conditions already impose the retarded causality structure, so we ignore this technicality here. The minus sign follows the prescription of~\cite{son2007viscosity}.}
\begin{equation}
    G^R_{\mathcal{J}^\alpha \mathcal{J}^\beta}= - \frac{\delta^2 W}{\delta \mathcal{A}_{\alpha} \delta \mathcal{A}_\beta} = - \frac{\delta \langle \mathcal{J}^\alpha \rangle _{\mathcal{A}} }{\delta \mathcal{A}_\beta}\,,
    \label{eq:normal_2point}
\end{equation}
the ratio of the ``response'' $\langle \mathcal{J}^\alpha \rangle _{\mathcal{A}}$ to the source $\mathcal{A}_\beta$. 
We denote this response function, obtained with Dirichlet boundary conditions, as $\Pi^{\alpha\beta}(\omega, \bm{q}) \equiv G^R_{\mathcal{J}^\alpha \mathcal{J}^\beta}$ in momentum space.\footnote{Our signs are chosen so as to make the response function match the Green's function; see~\cite{maeda_two_2010} for an extended discussion of the difference between the two.}
This gives, e.g., the conductivity via the Kubo formula
\begin{equation}
    \sigma(\omega) = \frac{i}{\omega} \Pi^{xx}(\omega, q = 0)\, .
    \label{eq:optical_cond_from_Kubo}
\end{equation}
Indeed, the conductivity captures the response of the current to an external electric field $\mathcal{E}^i = \mathcal{F}^{ti}$, so fixing $\mathcal{A}_\alpha$ is justified. A representative computation of the optical conductivity is shown in \cref{fig:no_DT}(a).\footnote{Note that the real part of the conductivity also contains a $\delta(\omega)$ contribution which is unresolved in \cref{fig:no_DT}. This results in an infinite DC conductivity due to the translational invariance of \cref{eq:S}.} 
We also show in \cref{fig:no_DT}(b) the density-density correlator 
$\Pi^{tt}(\omega,q)$
which displays a (zero) sound mode, dispersing in the zero-temperature limit as~\cite{van_den_eede_plasmons_2024,kovtun_lectures_2012}
\begin{equation}
    \omega (q) = v_s q\,,
    \label{eq:zero_sound}
\end{equation}
where the speed of sound is set by the dimension of the theory, which here is $v_s = \sqrt{\partial P/\partial \epsilon}=1/\sqrt{d} = 1/\sqrt{3}$.
The lack of a plasmon mode is a telltale sign that long-range Coulomb interactions in the boundary theory are missing.

\subsection{Dynamical boundary conditions}
\label{sec:dynamical_bcs}
To implement dynamical electromagnetism, we take the boundary field theory point of view: the gauge field should evolve dynamically in response to an external current, rather than being held fixed as an external source. 
To do so, we explicitly add dynamical electromagnetism to the boundary theory.
Let $W^{(0)}$ denote the original energy functional as follows from \cref{eq:Z_QFT}. By coupling the gauge field to an \textit{external} current, we obtain
\begin{equation}
    Z = \int \mathcal{D} \mathcal{A}_\mu e^{i W^{(0)}[\mathcal{A}_\alpha] + i \int \d^4 x \, \lp - \frac{1}{4}\mathcal{F}^2 + \mathcal{A}_\alpha \mathcal{J}^\alpha_\text{ext}\rp}\,.
    \label{eq:Z_mod}
\end{equation}
This defines the generating functional $W[\mathcal{J}_\text{ext}] = -i \ln Z$ of the theory with a dynamical photon, in which $\mathcal{J}_\text{ext}$ acts as the source for $\mathcal{A}_\alpha$. 
Writing \cref{eq:Z_mod} as $Z=\int\mathcal{D}\mathcal{A}\,e^{iS_\text{eff}[\mathcal{A};\mathcal{J}_\text{ext}]}$, the integral over $\mathcal{A}_\alpha$ is dominated at large $N$ by the stationary point of $S_\text{eff}$,
whose variation gives
\begin{equation}
    \delta S_\text{eff}  = \int \d^4 x \, \delta \mathcal{A}_\alpha \lsb \langle \mathcal{J}^\alpha\rangle + \partial_\beta \mathcal{F}^{\beta\alpha} + \mathcal{J}^\alpha_\text{ext} \rsb + \dots\,.
    \label{eq:delta_W_bdy}
\end{equation}
Setting this to zero gives Maxwell's equations with the holographic expectation value $\langle\mathcal{J}^\alpha\rangle$ as the internal current. 
The additional terms in \cref{eq:delta_W_bdy} enter as boundary terms on the gravity side, which correspondingly results in
\begin{equation}
    \delta S_{U(1)}  = \frac{1}{e}\oint_{\partial\text{AdS}} \d^4 x  \, \delta A_\alpha \lsb e J^\alpha + \frac{1}{e}\nabla_\beta F^{\beta\alpha} + \mathcal{J}_\text{ext}^\alpha\rsb \, + \dots\,
    \label{eq:delta_S_bdy_modified}
\end{equation}
in the U(1) sector, where we used \cref{eq:bdy_identification} to re-write the boundary gauge field and current in terms of the bulk fields. 
The dots here refer to the bulk term giving rise to the bulk equations of motion, which vanishes on-shell. A consistent variational problem in the bulk no longer requires $\delta A_\mu = 0$ on the boundary: Instead, the boundary term vanishes when the boundary condition
\begin{equation}
    \lp \frac{1}{e^2} \nabla_\beta F^{\alpha\beta} - J^\alpha \rp\bigg\vert_{r = 0} = J^\alpha_\text{ext}\,
    \label{eq:modified_BC}
\end{equation}
is satisfied, where we defined a re-scaled source $J^\alpha_\text{ext} = \mathcal{J}^\alpha_\text{ext}/e$ for neatness.

On this solution $W=S_\text{eff}$, so
\begin{equation}
    W[\mathcal{J}_\text{ext}] = W^{(0)}[\mathcal{A}_\alpha] + \int\d^4x\,\lp - \frac{1}{4}\mathcal{F}^2 + \mathcal{A}_\alpha\mathcal{J}^\alpha_\text{ext}\rp\,,
\end{equation}
with $\mathcal{A}_\alpha$ the solution of Maxwell's equations above. $W$ is thus the Legendre transform of $W^{(0)}-\frac14\int\mathcal{F}^2$, rather than of $W^{(0)}$ itself, with the external current as the variable conjugate to $\mathcal{A}_\alpha$, $\delta W/\delta\mathcal{J}^\alpha_\text{ext}=\mathcal{A}_\alpha$. 
When the Maxwell term is negligible it reduces to the plain Legendre transform of $W^{(0)}$, i.e., to alternative quantization.

These boundary conditions have ramifications for the holographic response functions. While one normally obtains the response of the current to a source gauge field, $\mathcal{J}^\alpha =- \Pi^{\alpha \beta}\mathcal{A}_\beta$, we can now study the response of the current to the external source 
$\mathcal{J}^\alpha_{\text{ext}}$.
Re-writing \cref{eq:modified_BC} in terms of the boundary fields with the usual gauge-fixing $\xi$-term added,
\begin{align}
    \lsb -\partial^2 \eta^{\alpha \beta} + (1 - \xi^{-1})\partial^\alpha \partial^\beta \rsb \mathcal{A}_\beta &= \mathcal{J}^\alpha + \mathcal{J}^\alpha_{\text{ext}} \,,
\end{align}
removes the zero eigenvalue of the differential operator acting on $\mathcal{A}_\beta$.
Defining $\mathcal{V}_{\alpha\beta}$ as the inverse of this operator,
\begin{equation}
    \mathcal{A}_\alpha = \mathcal{V}_{\alpha \beta}(\mathcal{J}^\beta + \mathcal{J}^\beta_{\text{ext}})\,.
\end{equation}
Inserting this into $\mathcal{J}^\alpha =- \Pi^{\alpha \beta}\mathcal{A}_\beta$ gives
\begin{align}
    \mathcal{J}^\alpha &= - \Pi^{\alpha \beta}\mathcal{V}_{\beta \gamma}(\mathcal{J}^\gamma + \mathcal{J}^\gamma_{\text{ext}}) \quad \implies \quad \mathcal{J}^\alpha = - \chi^{\alpha\beta} s_\beta\,,
    \label{eq:first_eq_that_defs_chi}
\end{align}
where we define the screened response function
\begin{equation}
    \chi^{\alpha\beta} = \lp \delta_\beta^{\delta} + \Pi^{\gamma\delta}\mathcal{V}_{\beta \gamma}\rp^{-1} \Pi^{\alpha \delta}\,,
    \label{eq:double_traced_chi}
\end{equation}
and the screened source
\begin{equation}
    s_\alpha = \mathcal{V}_{\alpha\beta}\mathcal{J}^\beta_{\text{ext}}\,.
\end{equation}
The source is thus the external current times the photon propagator, implementing the effects of screening. Subjecting the system to a given external current produces an internal current $\mathcal{J}^\alpha$ and gauge field $\mathcal{A}_\alpha$ that evolve dynamically according to Maxwell's equations on the boundary, embedded within a strongly correlated theory.
In momentum space, the photon propagator reads
\begin{equation}
    \mathcal{V_{\alpha\beta}} = \frac{\eta_{\alpha\beta}p^2 - (1 - \xi)p_\alpha p_\beta}{p^4}\,,
    \label{eq:photon_prop}
\end{equation}
where $p^\alpha = (\omega, \bm{q})$. We have numerically verified that any response function is independent of $\xi$ (it can also be seen explicitly in \cref{eq:finite_c_RPA} below). In the rest of the paper we therefore take the Feynman gauge $\xi=1$ for simplicity, 
which gives solutions satisfying the Lorenz gauge $p^\alpha \mathcal{A}_\alpha = 0$ on the boundary.

A pragmatic implementation of these boundary conditions thus amounts to fixing a single component of $s_\alpha$ and setting the rest to zero, making the extraction of
\begin{equation}
    \chi^{\alpha\beta}(\omega, \bm{q}) = - \frac{\delta \mathcal{J}^\alpha}{\delta s_\beta}
\end{equation}
numerically trivial. The corresponding practical version of the boundary condition \cref{eq:modified_BC} we implement is
\begin{equation}
    \lsb A_\alpha - e^2  \mathcal{V_{\alpha\beta}}J^\beta \rsb\bigg\vert_{r = 0} = e s_\alpha = \tilde{s}_\alpha\,,
    \label{eq:modified_BC_pragmatic}
\end{equation}
where $\tilde{s}_\alpha = e s_\alpha$ is a dimensionless source.
With $\xi = 1$ in the photon propagator \cref{eq:photon_prop}, we can use the definition \cref{eq:J_bulk} to re-write \cref{eq:modified_BC_pragmatic} as
\begin{equation}
    \lsb A_\alpha - \lp \frac{e^2 L}{2 \kappa^2} \rp  \frac{\partial_r A_\alpha }{p^2 r} \rsb\bigg\vert_{r = 0} =  \tilde{s}_\alpha\,,
\end{equation}
from which we may identify a dimensionless effective coupling $\tilde{e}^2 = e^2 L / (2 \kappa^2)$. While one expects $\kappa^2 \sim N^{-2}$ with holographic models valid in the large-$N$ limit, we may tune the bulk-boundary identification constant $e$ in \cref{eq:bdy_identification} arbitrarily. %
We therefore argue that any value of the \textit{dimensionless} coupling $\tilde{e}$ is also permissible from the boundary point of view.

\Cref{eq:modified_BC_pragmatic} is the key technical step needed to implement dynamical electromagnetism, and with it the long-range Coulomb interaction, in the boundary theory. From the viewpoint of the bulk gauge field, it is a mixed, Robin-type boundary condition, and thus not quite that of alternative quantization, where one instead fixes $J^\mu$ on the boundary.
One obtains normal quantization (Dirichlet) in the $\tilde{e} \to 0$ limit, and alternative quantization (Neumann) as $\tilde{e} \to \infty$ (keeping $\tilde{s}_\alpha$ fixed).

This implementation of dynamical electromagnetism can also be viewed as a double-trace deformation of the boundary CFT~\cite{witten_multi-trace_2002,muck_improved_2002,mauri_screening_2019}. The construction above makes the physical role of the new source term --- the external current --- explicit, and by taking \cref{eq:modified_BC,eq:bdy_identification} seriously, we ensure that the boundary value of the gauge field satisfies Maxwell's equations. This is the key idea we use to formulate the surface plasmon polariton response below.

Boundary conditions of this sort have been used to study the magnetohydrodynamics of plasmas~\cite{ahn_holography_2023} and the modeling of holographic superconductors~\cite{natsuume_holographic_2022,jeong_collective_2023}. A similar procedure can be implemented for the metric field, giving a dynamical graviton on the boundary~\cite{ishibashi_semiclassical_2023}. Dynamical boundary fields can also be obtained from bulk theories with higher-form symmetries~\cite{grozdanov_generalised_2019}, and the two approaches have been shown to be equivalent~\cite{dewolfe_generalized_2021}.

\subsection{Plasmon modes}
\label{sec:plasmon_modes}
The modified boundary condition \cref{eq:modified_BC_pragmatic} shifts the spectrum of quasinormal modes of the theory, which now correspond to excitations that can exist when the corresponding source is set to zero. 
This condition ($s_\alpha = 0$) is equivalent to
\begin{equation}
    \nabla_\beta \mathcal{F}^{\alpha \beta} = \mathcal{J}^\alpha\,,
\end{equation}
i.e., self-sustaining ($\mathcal{J}^\alpha_\text{ext}=0$) solutions to Maxwell's equations in the boundary theory. These modes correspond to the poles of the screened correlator $\chi^{\alpha\beta}$. Focusing on the longitudinal sector, the screened density-density response function is given by
\begin{equation}
    \langle \rho \rho \rangle = \chi^{tt}(\omega, \bm{q}) = \frac{\Pi^{tt}(\omega, \bm{q})}{1 - \frac{1}{\bm{q}^2} \Pi^{tt}(\omega, \bm{q})}\,,
    \label{eq:double_traced_rhorho}
\end{equation}
which resembles the random phase approximation (RPA) often employed in conventional many-body physics~\cite{giuliani_quantum_2005}. Importantly, however, the polarization tensor $\Pi^{\alpha\beta}(\omega, \bm{q})$ appearing here is not the one-loop particle-hole bubble constructed from weakly interacting electron propagators, but rather the fully interacting Green's function of a strongly correlated large-$N$ system~\cite{mauri_applications_2022}, as is evident from the sound mode of $\Pi^{tt}(\omega, \bm{q})$ shown in \cref{fig:no_DT}(b). The RPA-type structure arises from the double-trace deformation nature of the boundary terms added, leading to a geometric resummation exact at leading order in $1/N$, rather than a selective diagrammatic resummation.
\begin{figure}[t]
    \centering
    \includegraphics[width=\linewidth]{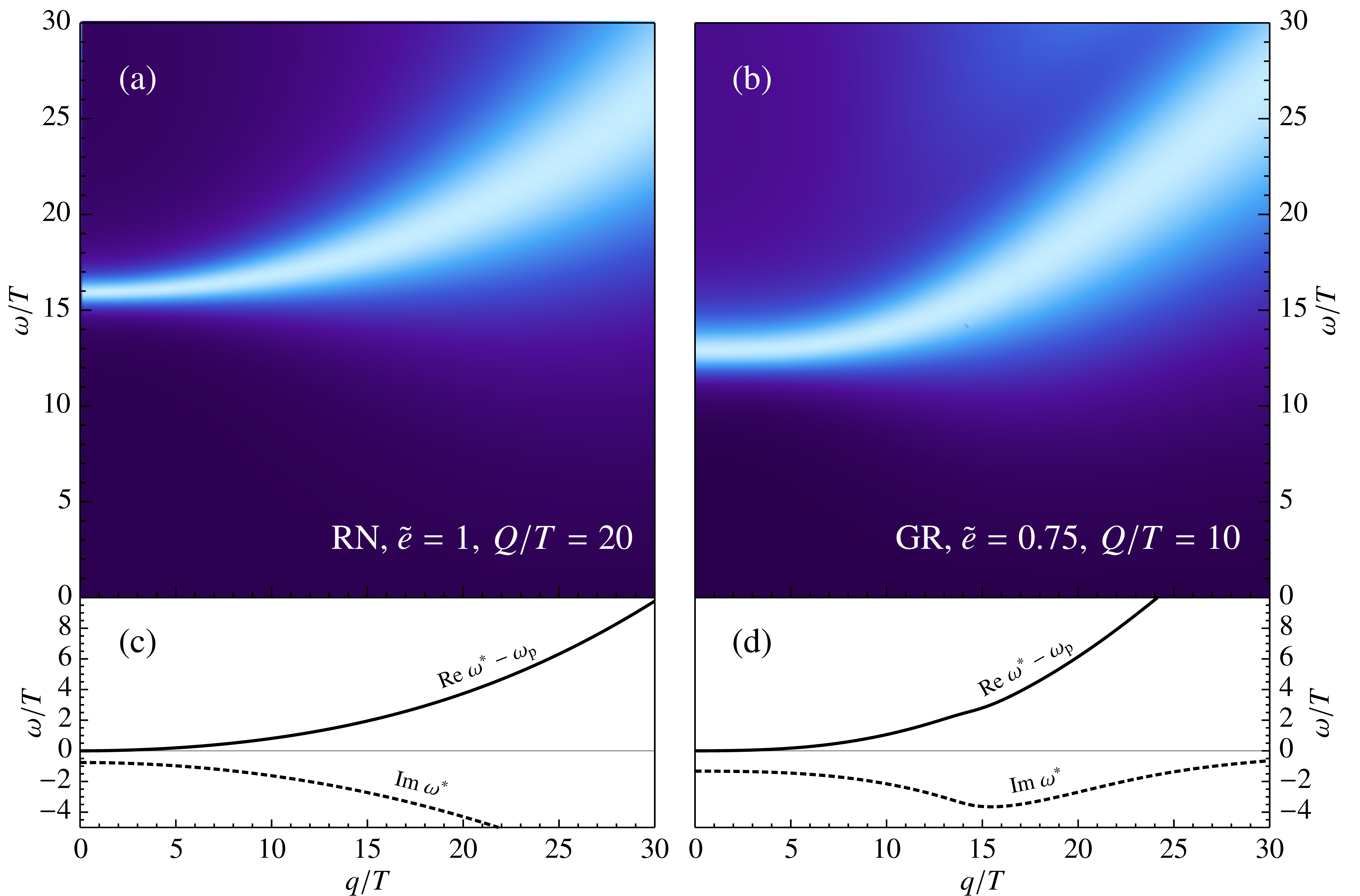}
    \caption{\textbf{(a-b)} Density-density response function $\chi^{tt}(\omega, q)$ (normalized to its maximum at each $q$) computed with dynamical boundary conditions, \cref{eq:modified_BC}, for both the RN and GR models (the parameters for the GR models are chosen so as to produce a comparable plasma frequency). The color scale is linear, in arbitrary units.
    \textbf{(c-d)} Dispersion of the corresponding plasmon mode $\omega^*$. The real part is offset by the plasma frequency $\omega_\text{p} \equiv \Re \omega^*(q=0)$ for visibility. There is finite damping even at $q=0$. 
    }
    \label{fig:density-density}
\end{figure}

The pole in \cref{eq:double_traced_rhorho} describes one of the new collective modes enabled by the long-range Coulomb interaction: the bulk plasmon. 
\Cref{fig:density-density} shows a representative calculation of both the screened density-density response function $\chi^{tt}(\omega, q)$ and the exact dispersion of the bulk plasmon mode (we denote by $\omega^*(q) \in \mathbb{C}$ the plasmon mode, such that the plasma frequency is $\omega_\text{p} \equiv \Re \omega^*(q=0)$). Comparing with \cref{fig:no_DT}(b), the zero sound mode has acquired a gap, and the finite damping at $q\to 0$ characteristic of holographic plasmons is evident~\cite{gran_plasmons_2020}.

\subsubsection{Hydrodynamic analysis}
\label{sec:hydro_analysis}
The unscreened density-density correlator can be parametrized from relativistic hydrodynamics as~\cite{kovtun_lectures_2012,mauri_coulomb_2022,van_den_eede_plasmons_2024}
\begin{equation}
    \Pi^{tt}_\text{Hydro}(\omega, q) = \frac{q^2(\omega \mathcal{D} + i v_s^2 D_d \beta q^2)}{\omega^3 + i \omega^2 q^2 (2D_s + D_d) - \omega q^2 v_s^2 - i v_s^2 D_d q^4}
    \label{eq:Pi_hydro_stoof}
\end{equation}
where $\mathcal{D}$ is the Drude weight, $\beta = (\partial \rho/\partial \mu)_T$ is the hydrodynamic compressibility, 
and where $D_s$ and $D_d$ are diffusion constants for sound and charge, respectively. This response function describes a diffusive mode ($\omega_D = -i D_d q^2$)
and two linearly dispersing sound modes ($\omega_\pm = \pm v_s q - i D_s q^2 $).
Assuming the full unscreened response to be composed of the hydrodynamic approximation \cref{eq:Pi_hydro_stoof} along with an incoherent contribution,\footnote{This is an approximation: the hydrodynamic modes also receive corrections from the incoherent sector at higher orders. We thank Blaise Goutéraux for pointing this out.}
\begin{equation}
    \Pi^{tt}(\omega, q) \approx \Pi^{tt}_\text{Hydro}(\omega, q) + q^2 \Xi(\omega, q)\,,
\end{equation}
an insertion into 
the dressed response \cref{eq:double_traced_rhorho} results in a diffusive mode\footnote{The diffusive modes are not visible in \cref{fig:no_DT,fig:density-density} due to the scale; the residues of the other poles are much larger and thus dominate visually.}:
\begin{equation}
    \omega_D(q) = - i \frac{D_d \beta v_s^2}{\mathcal{D}} q^2\,,
\end{equation}
as well as the plasmon
\begin{align}
    \omega_\text{Plasmon}(q) &= \pm \lsb \sqrt{\mathcal{D}} \lp 1 + \frac{\Xi}{2}\rp + q^2 \frac{v_s^2}{2 \sqrt{\mathcal{D}}}\lp 1 - \frac{\Xi}{2}\rp \rsb \\
    & \quad - i q^2 \lp D_s +  \frac{D_d (\mathcal{D}- \beta v_s^2)}{2 \mathcal{D}}\rp 
    \label{eq:estimated_plasmon}
\end{align}
to order $q^2$ and to lowest order in the incoherent contribution $\Xi(\omega, q)$.
The Coulomb interaction thus serves to both shift the diffusion constant of the diffusive mode ($D_d \to D_d \beta v_s^2 /\mathcal{D}$) and to promote the sound modes into gapped plasmon modes. Note that the damping of the plasmon at zero momentum is purely due to the incoherent, non-hydro contribution $\Im \Xi(\omega, q=0)$.
Note also that within our definition of the coupling, any (current) response is proportional to $\tilde{e}^2$. Accordingly, $\Xi(\omega, q) \propto \tilde{e}^2$ in \cref{eq:estimated_plasmon}, so a stronger coupling grows this contribution. Finally, since also $\Pi^{tt}(\omega,\bm{q}) \propto \tilde{e}^2$, larger $\tilde{e}$ means that the solution to the pole of \cref{eq:double_traced_rhorho} will be at larger $\omega$ and $\bm{q}$, which moves one further from the regime of validity of the hydrodynamic expression \cref{eq:Pi_hydro_stoof}.

A concrete estimate of the plasma frequency may be obtained from the zeroth-order-in-$q$ hydrodynamic part of the plasmon mode \cref{eq:estimated_plasmon}.
In the models of interest, this gives
\begin{align}
    \omega_\text{p}^{\text{(RN)}} &\approx \sqrt{\mathcal{D}_\text{RN}} =
    \frac{e Q}{\kappa}\sqrt{\frac{3}{3 + 2 r_h^2 Q^2}} = \sqrt{2}\,\tilde{e}\, Q\sqrt{\frac{3}{3 + 2 r_h^2 Q^2}}\,, \\
    \omega_\text{p}^{\text{(GR)}} &\approx \sqrt{\mathcal{D}_{\text{GR}}}=
    \frac{e Q}{\kappa} = \sqrt{2}\,\tilde{e}\, Q
    \,,
    \label{eq:hydro_omegaP}
\end{align}
where the Drude weights are related to the thermodynamic density $\rho$, energy density $\epsilon$ and pressure $P$ as $\mathcal{D} = \rho^2/(\epsilon+P)$; see \cref{app:bg_sols} for further details. In the last equalities we used $e/\kappa = \sqrt{2}\,\tilde e$ (with $L=1$).

\subsubsection{Plasma frequency scaling}
\begin{figure}[t]
    \centering
    \includegraphics{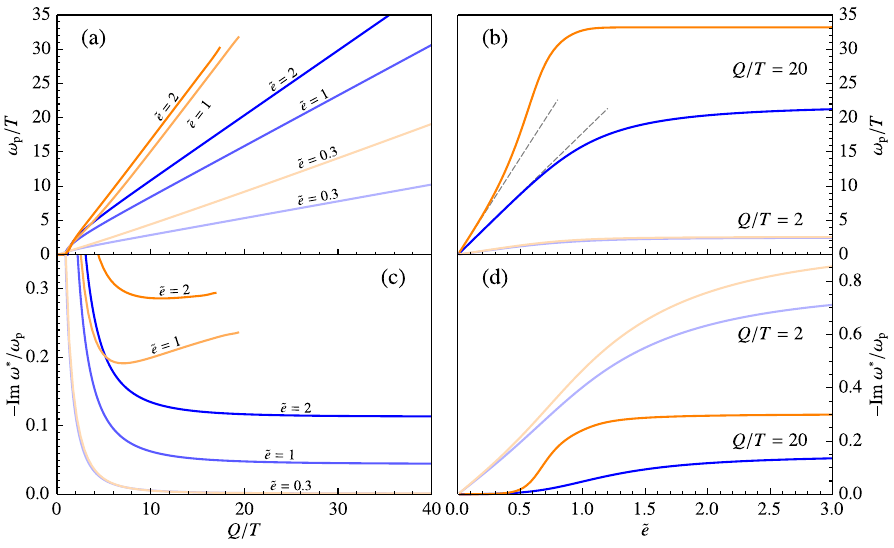}
    \caption{\textbf{(a-b)} Plasma frequency and its dependence on the parameter $Q$, controlling the geometry, and the coupling strength $\tilde{e}$. \textbf{(c-d)} Ratio of the imaginary part of the plasmon mode $\omega^*(q=0)$ to the plasma frequency, and its dependence on $Q$ and $\tilde{e}$.
    Blue (orange) colors correspond to the RN (GR) model.
    The curves for the GR model have been terminated in the regime where a single-frequency description fails.
    In panel (b), the hydrodynamic approximations \cref{eq:hydro_omegaP} are shown as dashed lines.
    }
    \label{fig:omega_p_scaling}
\end{figure}

In \cref{fig:omega_p_scaling}, we show a numerical computation of the plasma frequency $\omega_\text{p}$ for both the RN and GR models, as a function of $Q/T$ and $\tilde e$.
Panel (a) shows that the plasma frequency generally grows linearly with increasing $Q$, as expected from \cref{eq:hydro_omegaP}. The exception is at very small $Q/T$, where the plasma frequency vanishes completely: this is the ``exotic'' dispersion discovered in Ref.~\cite{gran_exotic_2019}, where the plasmon originates from the collision of two diffusive modes near $Q/T \sim \mathcal{O}(1)$.
Additionally, for the GR model at $\tilde{e} \gtrsim 1$ beyond $Q/T \simeq 20$, repeated hybridizations with neighboring `non-hydrodynamic' modes broaden the density response substantially, preventing an unambiguous identification of a single plasmon pole. We therefore terminate the curves in this regime. This scenario might, however, be desirable for modeling the charge response of strange metals, which show a strongly damped peak~\cite{mitrano_anomalous_2018,husain_charge_2020,vries_comparative_2025,vries_reexamining_2026}.

Panel (b) shows that the hydrodynamic expressions \cref{eq:hydro_omegaP} (gray dashed lines) hold only for small $\tilde{e}$. 
Beyond this regime the plasma frequency saturates as $\tilde{e}$ increases. To achieve a large ratio $\omega_\text{p}/T$ one should therefore take $\tilde{e} \gtrsim 1$ and $Q/T$ as large as possible: for instance, in the cuprate superconductor Bi$_2$Sr$_2$CaCu$_2$O$_{8+x}$ the plasma frequency is roughly \SI{1}{\electronvolt}~\cite{vries_comparative_2025}, giving $\omega_\text{p}/T \sim 40$ at room temperature. As is clear from \cref{eq:hydro_omegaP}, however, the plasma frequency technically depends on the prefactor in front of the action, typically unfixed in bottom-up holographic models. Ref.~\cite{van_den_eede_plasmons_2024} argued that this freedom may be used phenomenologically to match experimentally relevant plasma frequencies. In the present framework, part of this freedom is equivalently encoded in the coupling $\tilde{e}$. Regardless of interpretation, larger $\tilde{e}$ substantially enhances the damping of the plasmon pole, \cref{fig:omega_p_scaling}(d).

Together, these results show that increasing the effective Coulomb coupling $\tilde{e}$ cannot raise the plasma frequency indefinitely. 
The strongly interacting sector has only a finite amount of charge spectral weight available, so once $\tilde{e}\gtrsim 1$, the medium itself, rather than the coupling, becomes the bottleneck. 
This differs qualitatively from a conventional metal, where a large plasma frequency simply reflects a large carrier density. Here, a large $\omega_\text{p}/T$ instead requires the geometry to be driven deep into the AdS$_2$-like, locally quantum-critical infrared ($Q/T\gg1$), and the same mechanism that raises the plasma frequency also exposes the mode more strongly to the quantum-critical continuum, enhancing its damping. 
We will therefore generally focus on $Q/T \gtrsim 20$ and $\tilde{e}$ of order one from this point on.

\subsection{Polarization and magnetization in holographic models}
\label{sec:polarization_magnetization}%
As the dynamical boundary conditions correspond to imposing Maxwell's equations on the boundary, they open up the possibility of modeling general electromagnetic setups in strongly correlated systems with holographic models. To this end we want access not only to the current and the $\mathcal{E}$ and $\mathcal{B}$-fields in the material, but to all the macroscopic fields, the topic of this section.
Starting from the decomposition of the total boundary current,
\begin{equation}
    \calJ_{\text{tot}}^\alpha = \calJ^\alpha
    + \calJ_{\text{ext}}^\alpha \,, \qquad \mathcal{J}^\alpha
    = (\rho, \bm{\mathcal{J}})\,,
\end{equation}
the internal 3-current $\bm{\calJ}$ may be further decomposed into contributions from a polarization $\bm{\calP}$ and magnetization $\bm{\calM}$ as
\begin{equation}
    \bm{\mathcal{J}} = \pdv{\bm{\calP}}{t} + \nabla \times \bm{\calM}\,.
    \label{eq:JPM}
\end{equation}
The polarization and magnetization allow one to obtain the displacement and magnetic fields $\bm{\calD}$ and $\bm{\calH}$ from constitutive relations, that in momentum space read
\begin{align}
    \bm{\calD} = \bm{\calE}+\bm{\calP} = \tensor{\varepsilon(\omega, \bm{q})}{^i_j}\mathcal{E}^j \,, \quad \bm{\calB} =\bm{\calH} +\bm{\calM} = \mu_m(\omega, \bm{q}) \bm{\calH}\,,
    \label{eq:constitutive_relation}
\end{align}
where $\varepsilon(\omega, \bm{q})$ and $\mu_m(\omega, \bm{q})$ are the dielectric function (permittivity) and dynamical magnetic permeability, respectively.\footnote{The subscript is used to distinguish $\mu_m$ from the chemical potential, $\mu$.}

Even in isotropic models, non-local effects make $\varepsilon(\omega, \bm{q})$ tensorial in general. In a coordinate system not necessarily aligned with $\bm{q}$, the principal longitudinal/transverse components of the dielectric tensor are
\begin{equation}
    \varepsilon_L (\omega, \bm{q}) = \frac{\bm{q} \cdot \bm{\calD}}{\bm{q}\cdot\bm{\calE}}\,,
    \qquad \varepsilon_T (\omega, \bm{q}) =
    \frac{\bm{\calD}_T \cdot \bm{\calE}_T}{\bm{\calE}_T\cdot \bm{\calE}_T} \, ,
    \label{eq:epsilon_LT_decomposition}
\end{equation}
where $\mathcal{E}_T^i = (\delta^{ij}-\hat{q}^i \hat{q}^j)\mathcal{E}_j$ and $\hat{\bm{q}} = \bm{q}/\abs{\bm{q}}$, and likewise for $\bm{\mathcal{D}}_T$.
In a (quasi-)hydrodynamic approximation, where the current relaxes at a rate $\gamma$, one obtains the Drude-like expressions~\cite{von_baltz_plasmons_1995}
\begin{equation}
    \varepsilon_L (\omega, \bm{q}) = 1 - \frac{\omega_\text{p}^2}{\omega(\omega + i \gamma ) - \beta q^2}, \qquad \varepsilon_T (\omega, \bm{q}) = 1 - \frac{\omega_\text{p}^2}{\omega(\omega + i \gamma )}\,,
    \label{eq:epsilon_LT}
\end{equation}
where $\beta$ depends on the pressure of the system.
The longitudinal component $\varepsilon_L$ thus carries a stronger momentum dependence in general. A tensorial magnetic permeability requires an anisotropy in the material itself, which we do not consider here.

By assuming that the current obtained in a holographic model obeys Maxwell's equations on the boundary,\footnote{While one may use the conductivity as obtained with normal Dirichlet boundary conditions in \cref{eq:optical_cond_from_Kubo}, a consistent treatment should impose the dynamical boundary conditions of \cref{sec:dynamical_bcs}.} it is possible to obtain the dielectric function from the conductivity,
\begin{equation}
    \varepsilon(\omega) = 1 + \frac{i \sigma(\omega)}{\omega}\,.
    \label{eq:optical_diel_of_sigma}
\end{equation}
While relevant in most holographic calculations involving only transverse or longitudinal fields, this relation is exact only at $\bm q=0$, because at finite momentum the magnetization contributes to the current through $\nabla\times\bm{\mathcal M}$ in \cref{eq:JPM}~\cite{gran_holographic_2018}. 
We do not wish to a priori assume that the dynamical fluctuations of the magnetization are parametrically smaller than those of the polarization, given the strongly correlated nature of the theory, so we look instead for independent expressions for the permittivity and permeability. (We indeed find that the magnetic fluctuations are of order one in units of the bulk speed of light squared, as we show in \cref{subsec:magnetic} below.)
Such a calculation was first presented in Ref.~\cite{amariti_holographic_2011}, in a small-$q$ expansion of the Green's functions, to study the refractive index of strongly coupled systems (see also~\cite{forcella_electromagnetic_2014}).
In the following we present a general method to obtain the permittivity and permeability exactly, by calculating the polarization and magnetization. 
This discussion does not depend on the dynamical boundary conditions of the previous section. Similar expressions for the background magnetization, relevant for the thermodynamics of dyonic black holes, were obtained in~\cite{hartnoll_theory_2007,donos_dc_2016}.

Since $\bm{\calP}$ and $\bm{\calM}$ are two 3-vectors in the boundary theory, we look for an expression for them in terms of the boundary components of the bulk Maxwell field $F_{\mu\nu}$, which naturally decomposes into two 3-vectors. We can rewrite the boundary on-shell action, \cref{eq:PI_EM_action}, as
\begin{align}
    S_{U(1)}^* &= \frac{1}{4\kappa^2}\oint \d^4x \, A_\alpha \sqrt{-g}\, Z(\phi) F^{r\alpha}
    = \frac{1}{4\kappa^2}\oint \d^4x\, A_\alpha \lp \int \d r\, \partial_r \rp \sqrt{-g}\, Z(\phi) F^{r\alpha} \\
    &= \frac{1}{4\kappa^2}\oint \d^4x\, A_\alpha \int \d r\, \partial_\beta \sqrt{-g}\,Z(\phi)  F^{\alpha\beta}
    = \frac{1}{4\kappa^2} \oint \d^4x\, A_\alpha \partial_\beta \lp \int \d r  \sqrt{-g}\, Z(\phi) F^{\alpha\beta} \rp \,,
\end{align}
where we used the bulk equations of motion, $\partial_\mu (\sqrt{-g}Z(\phi)F^{\mu\nu})=0$, and the radial integral is understood as the primitive function.
Comparing this to the typical $\mathcal{A}_\alpha \mathcal{J}^\alpha$ form of the boundary on-shell action (\cref{eq:PI_EM_action,eq:onshell_AJ_term}), we use \cref{eq:JPM} to identify a polarization and magnetization,
\begin{align}
    P^i &= \frac{1}{2 \kappa^2}\int^r \d r ' \sqrt{-g} \, Z(\phi)F^{it}~, \quad &\mathcal{P}^i &= \lim_{r \to 0} e P^i \,,\\
    M^i &= \frac{1}{4 \kappa^2} \int^r \d r' \sqrt{-g} \, Z(\phi)F^{jk}\epsilon_{jk}{}^i ~, \quad &\mathcal{M}^i &= \lim_{r \to 0} e M^i ~,
    \label{eq:PMdef}
\end{align}
where the indices are split as $\alpha = \{t, i\}$ and $\epsilon_{ijk}$ is the 3-dimensional Levi-Civita symbol. The factor of $e$ in the boundary identification follows \cref{eq:bdy_identification}, since $\bm{\calP}$ and $\bm{\calM}$ constitute the full current. The polarization and magnetization inherit a logarithmic divergence as $r \to 0$ in odd bulk spacetime dimensions from the current, regulated by the same boundary counterterm as the current, as shown in \cref{app:renormalization}.
We compute the radial integrals at fixed boundary time $t$ (see \cref{app:renormalization} for details).

With these definitions, the decomposition
\begin{equation}
    J^i = \pdv{P^i}{t} + \epsilon^{ijk} \partial_j M_k
    \label{eq:JPM_bulk}
\end{equation}
holds throughout the entire bulk, provided the integration constants in \cref{eq:PMdef} are chosen appropriately, since the radial derivative of \cref{eq:JPM_bulk} is the bulk Maxwell equation. 
Solving the bulk equations of motion in a series expansion near the horizon shows that it is consistent (for our non-magnetically charged black hole) to set $M^i = 0$ at the horizon, whereby the integration constant of $P^i$ follows from imposing \cref{eq:JPM_bulk} there.

\subsection{The coupling strength}
\label{subsec:coupling}
We now discuss a small but important subtlety that motivates our introduction of the coupling constant through \cref{eq:bdy_identification}. For ease of discussion we take $\bm{q}= 0$, so that the dielectric function is scalar-valued and can be obtained from \cref{eq:constitutive_relation} as
\begin{equation}
    \varepsilon(\omega) = 1 + \frac{\mathcal{P}}{\mathcal{E}}\,,
    \label{eq:eps=1+PE}
\end{equation}
where $\mathcal{P} = \abs{\bcalP}, \mathcal{E} = \abs{\bcalE}$. The plasmon mode $\omega^*$ (at $\bm{q}=0$) is defined by $\varepsilon(\omega^*) = 0$, which should coincide with the pole of the density-density correlator in \cref{eq:double_traced_chi}. Previous studies of dynamical boundary conditions have often introduced the coupling $e$ directly in \cref{eq:Z_mod} (e.g., in the denominator before the kinetic term), without the factors of $e$ in the identification of the boundary gauge field and current in \cref{eq:bdy_identification}~\cite{mauri_screening_2019,romero-bermudez_anomalous_2019,mauri_coulomb_2022,andrade_charge_2019,van_den_eede_plasmons_2024}. While this leads to a pole of the density-density correlator of the form
\begin{equation}
  s_\alpha \big\vert_{\omega = \omega^*} = \lim_{r \to 0} A_\alpha - e^2 \mathcal{V}_{\alpha\beta} J^\beta \big\vert_{\omega = \omega^*} = 0\,,
\end{equation}
carrying the $e$-dependence shown in \cref{fig:omega_p_scaling}, it does \emph{not} give an $e$-dependent plasma frequency as defined from the dielectric function \cref{eq:eps=1+PE}. This is precisely why we introduce the coupling through \cref{eq:bdy_identification} instead, giving an equivalent definition of the pole:
\begin{align}
    \tilde{s}_\alpha \big\vert_{\omega = \omega^*} = 
    \lim_{r \to 0} A_\alpha - e^2 \mathcal{V}_{\alpha\beta} J^\beta \big\vert_{\omega = \omega^*} = 0\,,
    \label{eq:source_zero_with_our_e}
\end{align}
but importantly, also leads to
\begin{equation}
    \varepsilon(\omega^*) = \lim_{r \to 0} 1 + e^2 \frac{P}{E} \big\vert_{\omega = \omega^*} = 0\,,
\end{equation}
which introduces the same $e$-scaling through an increase in the effects of the polarization. The pole of the density-density correlator thus matches the zero of the dielectric function, giving a consistent definition of the plasmon pole.

The conductivity $\sigma^{ij} \propto \delta \langle \mathcal{J}^i \rangle/\delta \mathcal{A}_j = e^2 \delta {J}^i /\delta {A}_j \vert_{r=0}$ depends on $e$ only through an overall scale, $\sigma \propto e^2$. The dielectric function is more sensitive to $e$, since it biases the polarization's contribution relative to the constant $1$ in \cref{eq:eps=1+PE}: decomposing the optical conductivity into a Drude-like $\sigma_D(\omega)$ and an incoherent conductivity $\sigma_{\text{inc}}(\omega)$~\cite{davison_dissecting_2015}, a larger $e$ increases both, but --- because the models considered here do not break translational invariance, making the Drude part non-dissipative --- the damping of the zero-momentum plasmon pole seen in \cref{fig:omega_p_scaling}(d) comes entirely from $\sigma_{\text{inc}}$.\footnote{
This is the same statement as in the hydrodynamic analysis of \cref{sec:hydro_analysis}: by the Ward identity, $\Pi^{tt} = (\bm q^2/\omega^2)\Pi^{xx}$, so the incoherent term $\bm q^2\Xi$ in $\Pi^{tt}$ corresponds to $\sigma_\text{inc}(\omega) = i\omega\,\Xi(\omega,\bm q = 0)$, and the zero-momentum damping is set by $\Im\Xi$.}

Note that $e$ need not be interpreted as the coupling constant of the boundary theory. It instead reflects the freedom in identifying the boundary quantities, since only the product $\mathcal{A}_\alpha\mathcal{J}^\alpha$, which is independent of $e$, must be consistently identified across the boundary. There is thus no reason to set it small, e.g., as the fine structure constant $e^2 \sim 4\pi/137$~\cite{romero-bermudez_anomalous_2019}. Instead, it is a model parameter tuning how strongly the dissipative black-hole dynamics feed into the bulk electromagnetic fields, and hence into the dielectric function and permeability of the medium, in turn affecting not only the plasma frequency and zero-momentum damping, but the dielectric function as a whole.

\subsection{Holographic dielectric function}
\label{sec:holo_dielectric}
\begin{figure}[t]
    \centering
    \includegraphics[width=1\linewidth]{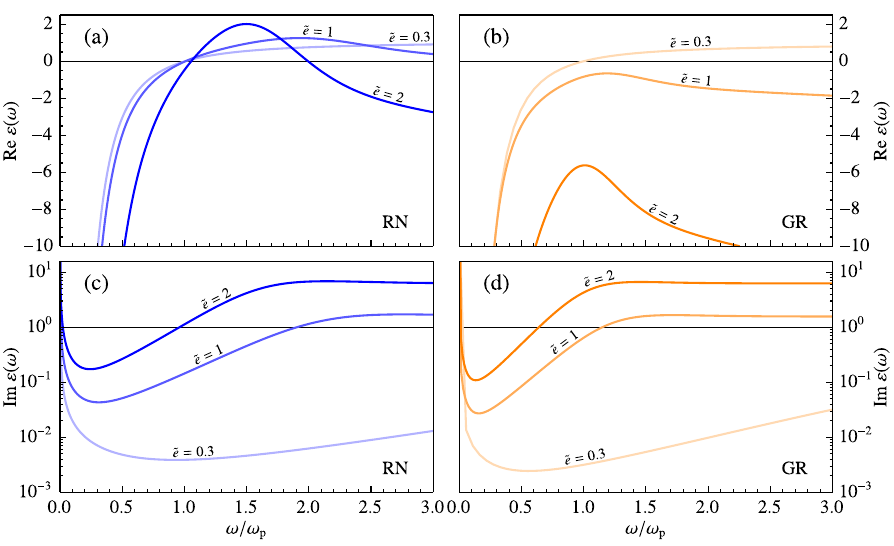}
    \caption{Optical dielectric function $\varepsilon(\omega)$ of the Reissner-Nordstr{\"om} \textbf{(a,c)} and Gubser-Rocha \textbf{(b,d)} models as a function of $\omega/\omega_\text{p}$ for $\tilde{e}=0.3,1,2$ at $Q/T = 20$. Larger values of $\tilde{e}$ greatly increase the dissipation and result in the real part never crossing zero for the Gubser-Rocha model.}
    \label{fig:dielectric_function}
\end{figure}

With the decomposition \cref{eq:epsilon_LT_decomposition}, it is straightforward to compute the longitudinal and transverse dielectric functions in the holographic models \cref{eq:S}. We find numerically that the transverse dielectric function is completely momentum-independent, $\varepsilon_T (\omega, \bm{q}) = \varepsilon_L (\omega, \bm{q}=0) = \varepsilon(\omega)$.\footnote{This is the case when the radial integrals in \cref{eq:PMdef} are taken at fixed $t$. See \cref{app:renormalization} for details.}
We show the real and imaginary parts of the optical dielectric function $\varepsilon(\omega)$ in \cref{fig:dielectric_function}(a) for various values of $\tilde{e}$. The scaling behavior can be understood from the pole in \cref{eq:double_traced_rhorho}, which is proportional to the dielectric function:
\begin{equation}
    1 - \frac{\Pi^{tt}(\omega, \bm{q})}{\bm{q}^2} = 0 \quad \iff \quad \omega^2 - \Pi^{xx}(\omega, \bm{q}) = 0\,.
    \label{eq:omega^2=Pi}
\end{equation}
In the optical $\bm{q}=0$ limit, the low-energy hydrodynamic approximation \cref{eq:Pi_hydro_stoof} gives $\Pi^{xx}(\omega, \bm{q} = 0) \approx \mathcal{D}$ at small frequencies. Since $\Pi^{xx} \propto e^2$, smaller $\tilde{e}$ means the solution to \cref{eq:omega^2=Pi} lies closer to the regime where this approximation is valid. Indeed, panels (a) and (b) of \cref{fig:dielectric_function} show that the real part of the dielectric function is approximately Drude-like, $\Re \varepsilon(\omega) \approx 1 - \mathcal{D}/\omega^2$, for small $\tilde{e}$. 
\Cref{eq:omega^2=Pi} further shows that the dissipative part of the dielectric function is directly controlled by the imaginary part of $\Pi^{xx}(\omega, \bm{q})$. There is accordingly a substantial increase in dissipation with increasing $\tilde{e}$, cf.~\cref{fig:dielectric_function}(c,d), and the large dissipation near $\omega_\text{p}$ captures the finite lifetime of the plasmon mode at $\bm{q}=0$ discussed in \cref{sec:plasmon_modes}. The Gubser-Rocha model (\cref{fig:dielectric_function}(b,d)) exhibits an especially incoherent response, where for sufficiently large $\tilde{e}$, the real part of the dielectric function never crosses zero, and a well-defined plasmon ceases to exist.

At sufficiently large frequencies, the dielectric functions that cross zero near $\omega_\text{p}$ eventually cross zero a second time, which happens earlier for larger $\tilde{e}$ in the RN model (\cref{fig:dielectric_function}(a)).
This is a UV effect tied to the conformal asymptotics of the theory. Since the conductivity has scaling dimension $[\sigma]=d-2$, one expects $\sigma \sim \omega$ at high frequencies. In AdS$_5$, the logarithmic counterterm modifies the imaginary part\footnote{As detailed in \cref{app:renormalization}, the counterterm for the current is proportional to $F^2$, which in momentum space gives $F^2 \sim \omega^2 A_x^2$ and is thus purely real when $A_x$ is real, in turn affecting only the imaginary part of the conductivity.} of the conductivity as $\Im \sigma \sim \omega \log \omega$ (cf.~\cref{fig:no_DT}(a)), which in turn drives the high-frequency scaling of the dielectric function, $\Re \varepsilon \sim - \Im \sigma / \omega \sim - \log \omega$. Increasing $\tilde{e}$ biases the contribution from the current correlator to the total dielectric function, causing this UV behavior to appear at lower frequencies. 
This second zero should not be interpreted as a physical collective mode: it lies at a scale exponentially large in $1/\tilde e^2$, is present even at zero density, and is a symptom of the Landau pole of the running coupling in AdS$_5$; cf.~the ghost modes of~\cite{ishigaki_scheme_2026}.
The plasma and surface plasmon frequencies we are interested in lie below this scale, so it does not affect the physics studied here.

Note that the conformal UV asymptotics also imply that conventional conductivity sum rules are formally divergent. However, as in other holographic quantum critical systems, one may instead define subtracted sum rules after removing the universal CFT contribution~\cite{witczak-krempa_quasinormal_2012}.

\subsection{Introducing a finite speed of light}
\label{sec:finite_c}
The final step in building a complete theory of dynamical electromagnetism in the boundary theory is including retardation effects from a finite speed of light. For holographic models of condensed matter systems, the bulk speed of light $c_{B}=1$ is often interpreted as proportional to the Fermi velocity or the speed of sound in the boundary theory. For instance, the real part of the bulk plasmon mode shown in \cref{fig:density-density} disperses roughly as
\begin{equation}
    \omega = \omega_\text{p} + \frac{c_B^2}{6 \omega_\text{p}} q^2 + \dots
\end{equation}
with explicit factors of $c_B$. Contrasted with RPA calculations in Fermi liquid theory, which give~\cite{giuliani_quantum_2005}
\begin{equation}
    \omega(q) = \omega_\text{p} + \frac{3 v_F^2 }{10 \omega_\text{p}}q^2 + O(q^4)
    \label{eq:bp_approx_disp}
\end{equation}
in three spatial dimensions, the identification $c_B \simeq v_F$ is clear. The transverse current-current correlator, on the other hand, should exhibit a bulk plasmon-polariton mode described by the solution to $q^2 = \varepsilon(\omega) \omega^2/c^2$, which for a Drude dielectric function gives a dispersion $\omega^2 = \omega_\text{p}^2 + c^2 q^2$ asymptoting toward the light-line $\omega=cq$.

A consistent framework of electrodynamics must account for both of these modes simultaneously, which requires including the finite speed of light in the boundary theory through the shift
\begin{equation}
    \mathcal{V}_{\alpha\beta} = \frac{\eta_{\alpha\beta}}{p^2} \to \frac{\tilde{\eta}_{\alpha\beta}}{p_c^2}\,, \quad \tilde{\eta}_{\alpha\beta} = \text{diag}(-1, c^{-2}, c^{-2},\dots )\,, \qquad (\xi = 1)
    \label{eq:BC_finite_c}
\end{equation}
in the Coulomb matrix element entering the boundary conditions \cref{eq:modified_BC_pragmatic}. Here $c$ is a dimensionless velocity in units of the bulk speed of light $c_B \simeq v_F$, 
and we correspondingly take $p_c^2 = -(\omega/c)^2 + \bm{q}^2$. 
Indices are still raised and lowered with the unmodified Minkowski metric $\eta_{\alpha\beta}$, and all other contractions, in particular the Ward identities, use the field-theory momentum $p^\alpha = (\omega,\bm q)$.
Using \cref{eq:BC_finite_c}, the boundary condition $\mathcal{A}_\alpha=\mathcal V_{\alpha\beta}\mathcal J^\beta_\text{tot}$
gives $(\omega^2/c^2-\bm q^2)\mathcal A_t=\rho_\text{tot}$ and $(c^2\bm q^2-\omega^2)\mathcal A_i=\mathcal J^i_\text{tot}$. 
These are the Maxwell equations
\begin{equation}
    \nabla\cdot\bm{\mathcal E}=\rho_\text{tot}\,,\qquad c^2\,\nabla\times\bm{\mathcal B}-\partial_t\bm{\mathcal E}=\bm{\mathcal J}_\text{tot}\,,
    \label{eq:maxwell_c}
\end{equation}
written in the Lorenz gauge of the photon's light cone, $c^{-2}\partial_t\mathcal A_t-\nabla\cdot\bm{\mathcal A}=0$, with $\bm{\mathcal E}=\nabla\mathcal A_t-\partial_t\bm{\mathcal A}$ and $\bm{\mathcal B}=\nabla\times\bm{\mathcal A}$.
In the units of the medium (which corresponds to the bulk speed of light $c_B=1$), these correspond to a vacuum permittivity $\varepsilon_0=1$ and permeability $\mu_0=1/c^2$. 
Gauss's law, and with it %
the plasma frequency, is independent of $c$. 
The only 
change is the permeability, such that the constitutive relations \cref{eq:constitutive_relation} read $\bm{\mathcal D}=\bm{\mathcal E}+\bm{\mathcal P}$ and $\bm{\mathcal H}=c^2\bm{\mathcal B}-\bm{\mathcal M}$.\footnote{One could instead use $\mathrm{diag}(-c^2,1,1,1)$ in place of $\tilde\eta_{\alpha\beta}$, i.e.\ $c^2\mathcal V_{\alpha\beta}$. Since the boundary condition \cref{eq:modified_BC_pragmatic} depends only on $e^2\mathcal V_{\alpha\beta}$, this is equivalent provided $e\to e/c$. This corresponds to $\mu_0=1$, $\varepsilon_0=1/c^2$, and makes the value of $e$ needed for a given Coulomb strength depend on $c$.}

The speed of light thus shifts the relative contributions of the gauge field and current, much like the constant $e$, but it does so differently for time and space.\footnote{Note that one cannot introduce the speed of light by, e.g., changing the identification of the currents, as this would break the continuity equation $\partial_\alpha \mathcal{J}^\alpha = 0$.} In the non-retarded limit $c \to \infty$ one obtains dynamical, Robin-type boundary conditions in the time (density) components, but Dirichlet in the spatial sector. This type of boundary condition was employed in~\cite{romero-bermudez_anomalous_2019}, amounting to a double-trace deformation of the density $\mathcal{J}^t$ only, along with a gauge condition $\mathcal{A}_x = 0$.\footnote{This approach does not work in general: to study the spatial components of the response in any system with more than one non-zero spatial momentum component, even in the non-retarded limit, one should follow the procedure outlined here, fixing components of the source $s_\alpha$ at the boundary.}

To understand the effect of the explicit speed of light, we parametrize the unscreened polarization tensor $\Pi^{\mu\nu}$ in a basis adapted to the momentum $\bm{q}$, separating components longitudinal and transverse to the direction of propagation. The gauge invariance of the bulk field $A_\mu$ gives rise to Ward identities on the boundary,
\begin{equation}
    p_\alpha \Pi^{\alpha\beta} = 0\,,
    \label{eq:ward}
\end{equation}
where $p_\alpha=(-\omega,\bm q)$. 
Together with rotational invariance around $\bm{q}$, they imply that the correlator takes the form
\begin{equation}
    \Pi^{\alpha\beta}(\omega, \bm{q}) =
    \begin{pmatrix}
        \bm{q}^2 \Pi_L(\omega, \bm{q}) & \omega \bm{q} \Pi_L(\omega, \bm{q}) & 0 \\
        \omega \bm{q}\Pi_L(\omega, \bm{q}) & \omega ^2 \Pi_L(\omega, \bm{q}) & 0 \\
        0 & 0 & p_c^2 \Pi_T(\omega, \bm{q})
    \end{pmatrix}
    \,,
\end{equation}
in the $(t,\parallel, \bot)$ basis (with respect to $\bm{q}$), so the response is fully characterized by the longitudinal and transverse scalar correlators $\Pi_L(\omega, \bm{q})$ and $\Pi_T(\omega, \bm{q})$. In the transverse entry we have factored out $p_c^2=-(\omega/c)^2+\bm q^2$ for later convenience.

\begin{figure}[t]
    \centering
    \includegraphics{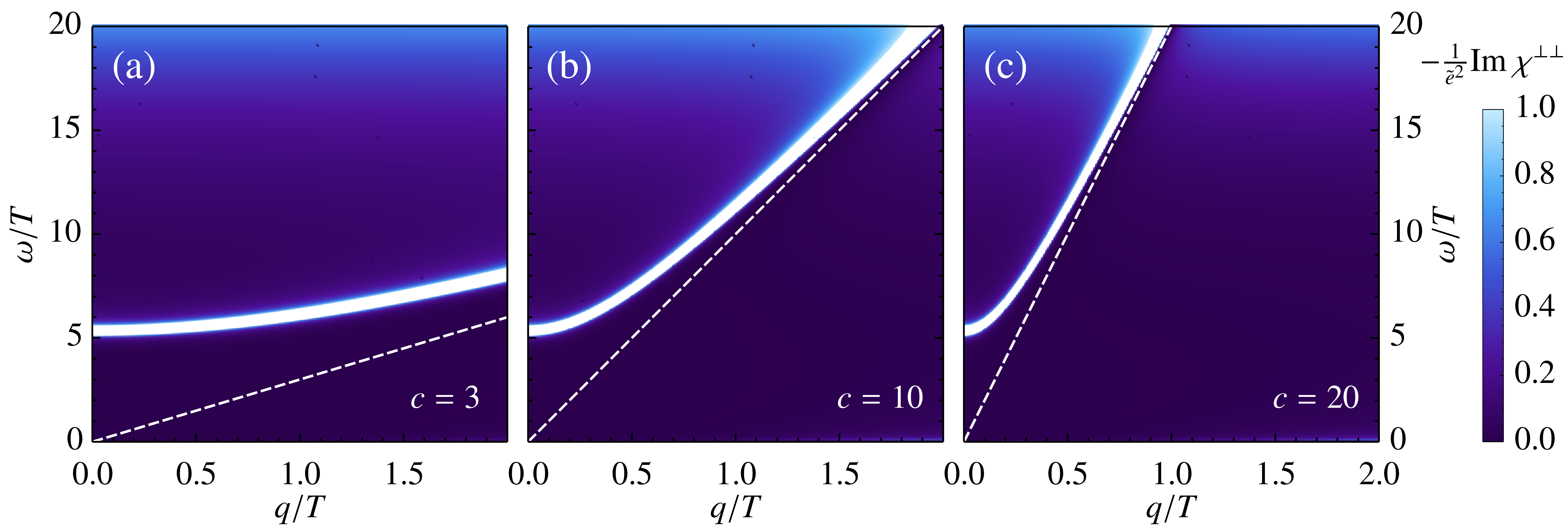}
    \caption{Transverse correlator $\chi^{\perp\perp}(\omega, q)$ of the Reissner-Nordstr{\"o}m model at $Q/T = 20$ and $\tilde{e}=0.3$
    subject to the modified boundary conditions in \cref{eq:BC_finite_c} introducing an explicit speed of light $c$ on the boundary. In all cases, the gapped bulk plasmon-polariton mode asymptotes towards the light-line $\omega = c q$ (dashed).}
    \label{fig:transverseJyJy}
\end{figure}

Inserting this ansatz into \cref{eq:double_traced_chi} with the modified Coulomb matrix element \cref{eq:BC_finite_c} gives
\begin{equation}
    \chi^{\alpha\beta}(\omega, \bm{q}) =
    \begin{pmatrix}
    \frac{\Pi_L(\omega,\bm{q})}{1- \Pi_L(\omega,\bm{q})}
    \begin{pmatrix}
        \bm{q}^2 & \omega \bm{q} \\
        \omega \bm{q} & \omega ^2
    \end{pmatrix}
    &
    \begin{matrix}
        0 \\ 0
    \end{matrix}
    \\
    \begin{matrix}
        0 & 0
    \end{matrix}
    &
    \begin{matrix}
        \frac{c^2 p_c^2 \Pi_T(\omega, \bm{q})}{c^2 + \Pi_T(\omega, \bm{q})}
    \end{matrix}
    \end{pmatrix}\,.
    \label{eq:finite_c_RPA}
\end{equation}
The longitudinal sector is thus manifestly independent of $c$, so the bulk plasmon is unaffected by the shift \cref{eq:BC_finite_c} and always disperses as \cref{eq:bp_approx_disp}.\footnote{This differs from the results of Appendix B in Ref.~\cite{romero-bermudez_anomalous_2019}. Reproducing their result requires a sign inconsistent with the Ward identities of the theory.} 
The transverse response, on the other hand, does exhibit a $c$-dependence. 
\Cref{fig:transverseJyJy} shows the numerically computed screened transverse correlator $\chi^{\perp\perp}$ for different values of $c$, exhibiting a bulk plasmon-polariton mode that asymptotes towards the light-line $\omega = c q$ as expected.\footnote{
At large enough frequencies the UV structure of the theory takes over, causing the response to deviate from the light-line as it transitions into a broad UV spectrum. This effect is enhanced in AdS$_{5}$ due to the scaling $\Pi^{xx}\sim \omega^2 \log \omega$ compared to $\Pi^{xx}\sim \omega$ in AdS$_{4}$, although a similar effect occurs there too. At very large frequencies, the light-line, corresponding to an on-shell photon, can be seen as a zero cutting through the UV spectrum. Larger $\tilde{e}$ enhances this effect, but as an artifact of the conformal UV nature of the theory it is tangential to the point of this figure, which is to show that \cref{eq:BC_finite_c} gives a consistent implementation of a finite speed of light.}

\section{Application: Surface plasmon polaritons}
\label{sec:spps}
Having established the theoretical framework of holographic electrodynamics in the previous section, we now turn to an application that requires some care for a consistent treatment. We focus on surface plasmon polaritons (SPPs), collective charge oscillations that travel along the interface between a metal and a dielectric.

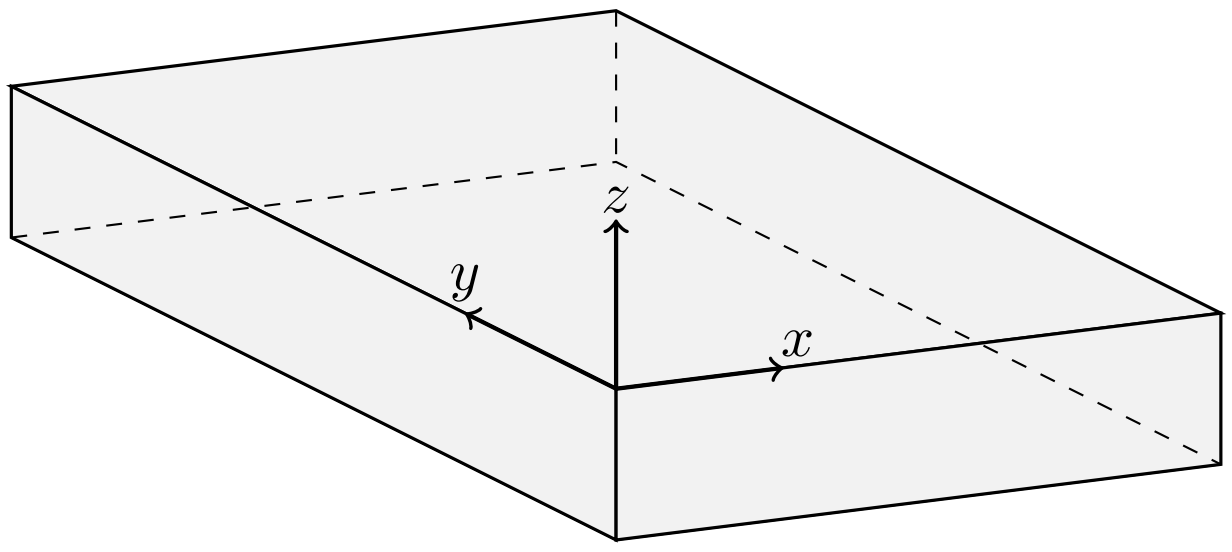
\begin{figure}[t]
    \centering
    \begin{tikzpicture}

\draw (0,-3) -- (-4,-1);
\draw (4,-2.5) -- (0,-3);

\draw [fill=gray!10, semithick](0,-2) -- (-4,0) -- (0,0.5) -- (4,-1.5) -- (0,-2);
\draw [fill=gray!10, semithick](0,-2) -- (-4,0) -- (-4,-1) -- (0,-3) -- (0,-2);
\draw [fill=gray!10, semithick](0,-2) -- (4, -1.5) -- (4,-2.5) -- (0,-3) -- (0,-2);

\draw [dashed](-4,-1) -- (0,-0.5) -- (4,-2.5);
\draw [dashed](0,0.5) -- (0,-0.5);

\draw [->, thick] (0, -2) -- (0, -0.88);
\draw [->, thick] (0, -2) -- (-1, -1.5);
\draw [->, thick] (0, -2) -- (1.1094, -1.861325);
\node (a) at (0, -0.75) {$z$};
\node (b) at (-1, -1.3) {$y$};
\node (c) at (1.2, -1.7) {$x$};

\end{tikzpicture}
    \caption{The surface plasmon polaritons are confined to the interface between a dielectric ($z > 0$) with constant and real relative permittivity $\varepsilon _1$ and a (strange) metal ($z < 0$) with an a priori undetermined dielectric function $\varepsilon (\omega, \bm{q})$. We take the SPPs to propagate in the $x$-direction.}
    \label{fig:plasmonsetup}
\end{figure}

To model SPPs, we consider a metal slab surrounded by a dielectric with constant, real relative permittivity $\varepsilon_1$, as shown in~\cref{fig:plasmonsetup}. The interface between the two media is at $z=0$, and without loss of generality the electromagnetic wave propagates along $x$. Idealizing a realistic setup, the metal slab extends infinitely in the $x$-$y$ plane and down to $z = - \infty$.

SPPs normally come from transverse magnetic (TM) modes only~\cite{maier_plasmonics_2007}, and we restrict our attention to those.\footnote{Systems with non-unity magnetic permeability can support transverse electric (TE) modes as well, but they remain decoupled~\cite{ruppin_surface_2000}.}
We make a general ansatz for the vector potential outside the slab ($z>0$),
\begin{equation}
    \calA\first = \lp \alpha_t \d t + \alpha_x \d x + \alpha_z \d z\rp e^{-i \omega t + i q_x x + i  q_z z}\,,
    \label{eq:ansatz_vac}
\end{equation}
with $\Im q_z > 0$ so that the mode is confined to the metal surface. For a non-magnetizing surrounding dielectric (e.g., vacuum), $\mathcal E$ and $\mathcal H$ follow directly from the potential.
In the absence of external currents, the curl parts of Maxwell's equations combine into a wave equation,
\begin{equation}
    \varepsilon_1 \frac{\omega^2}{c^2} = q_x^2 + q_z^2\,,
\end{equation}
the statement that $p_\mu =(-\sqrt{\varepsilon_1}\omega/c, q_x, 0, q_z)$ is light-like with the speed of light in the dielectric, $p_\mu p^\mu = 0$. With the SPP traveling in the positive $x$-direction, $q_x$ lies in the upper complex half-plane and $\omega$ in the lower half-plane, so the correct branch is
\begin{equation}
    q_z =
    \begin{cases}
        \sqrt{\varepsilon_1 \omega^2 /c^{2}- q_x^2}\,, \qquad \omega, k \in \mathbb{R} \\
        - \sqrt{\varepsilon_1 \omega^2 /c^{2} - q_x^2}\,, \quad \text{otherwise}
    \end{cases}
    \label{eq:lambda1}
\end{equation}
which ensures $\Im q_z > 0$, so the fields decay away from the surface into the dielectric at $z>0$.

For the fields inside the metal ($z<0$) we make the analogous ansatz
\begin{equation}
    \calA = \lp  \calA_t \d t +\calA_x \d x + \calA_z \d z\rp e^{-i\omega t + i k x + i\lambda z}\,,
    \label{eq:ansatz_metal}
\end{equation}
with amplitudes identified with those of the holographic model. A pillbox integration of Maxwell's equations demands that $\calE_x$ is continuous across the interface, so $q_x = k$. If both $\varepsilon(\omega, \bm{q})$ and $\mu_m(\omega, \bm{q})$ in the metal are non-trivial, only $\calE$ and $\calB$ follow directly from $\calA$. 
The displacement and magnetic fields instead follow from the constitutive relations \cref{eq:constitutive_relation} (with the appropriate factors of $c$ discussed in \cref{sec:finite_c}). This is why the polarization $\bcalP$ and magnetization $\bcalM$ must be obtained from the holographic model, alongside $\calA_\alpha$ and $\calJ^\alpha$, for a complete description of the electromagnetic behavior in the metal. We first discuss the conventional, textbook approach, which gives an approximate description of SPPs, before turning to a complete holographic implementation.
\subsection{Conventional SPP dispersion}
\label{subsec:SPP_conventional}
In the absence of surface charge densities and currents, the normal component of $\bcalD$ and the tangential component of $\bcalH$ are continuous, giving the interface condition
\begin{equation}
    \omega \varepsilon_1 \calE_x - q_z \calH_y = 0 \,,
    \label{eq:interfaceNormal}
\end{equation}
which, by \cref{eq:lambda1}, is an expression solely in terms of fields and wave-vector components in the metal.
The textbook SPP dispersion follows from \cref{eq:interfaceNormal} by using Maxwell's source-free equations in the metal, $\nabla\times \bcalH = \partial_t\bcalD$, to relate $\calH_y$ to $\calD_x$. Assuming the material is non-magnetizing ($\mu_m(\omega, \bm{q}) =1$) and neglecting non-local effects (i.e., taking $\varepsilon(\omega)$ as a scalar), \cref{eq:interfaceNormal} becomes
\begin{equation}
    \omega [\lambda \varepsilon_1 - q_z \varepsilon(\omega) ] \calE_x = 0\,.
\end{equation}
Combined with the wave equation in the metal, $\varepsilon (\omega) \omega^2/c^2 = k^2 + \lambda^2$, the wave-vector components can be solved for,
\begin{equation}
    k = \frac{\omega}{c} \sqrt{\frac{\varepsilon ( \omega) \varepsilon_1}{\varepsilon ( \omega) + \varepsilon_1}} \qq{or} \lambda = \pm  \frac{k^2}{\sqrt{\varepsilon_1\omega^2/c^2-k^2}}\,.
    \label{eq:SPPnormalSol}
\end{equation}
As in \cref{eq:lambda1}, the plus sign corresponds to $\omega$ and $k$ both strictly real, and the minus sign to either or both being complex, ensuring a confined ($\Im \lambda < 0$) mode for $\varepsilon_1 \omega < c k$.
We emphasize that this result holds only for values of $\omega$ and $k$ lying on the SPP dispersion curve: probing the system at arbitrary $\omega$, $k$ (e.g., in a response function $\chi^{tt}(\omega, \bm{q})$) may not admit non-trivial source-free solutions to Maxwell's equations, and the Ampère-Maxwell equation $\nabla\times\bm{\mathcal H}=\partial_t\bm{\mathcal D}$ must then be supplemented with an external current $\mathcal{J}_\text{ext}$, so that one solves an inhomogeneous rather than a homogeneous eigenvalue problem.

\begin{figure}[t]
    \centering
    \includegraphics[width=\textwidth]{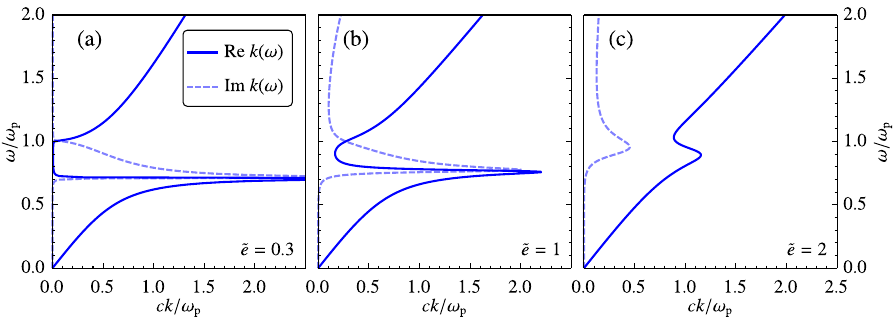}
    \caption{SPP dispersions $k(\omega)$ as obtained via \cref{eq:SPPnormalSol} for a metal-vacuum interface ($\varepsilon_1 = 1$) 
    for the Reissner-Nordstr{\"o}m model at $Q/T=20$, using the local dielectric function $\varepsilon(\omega,q = 0)$
    at three different values of $\tilde{e}$. 
    At larger $\tilde{e}$, the surface plasmon mode in the non-retarded limit appears to vanish at large $k$, and there is increased damping above the plasma frequency.
    }
    \label{fig:SPP_approxDisp}
\end{figure}

Although not fully self-consistent, this treatment helps illustrate how strong correlations modify the conventional SPP picture. As a first approximation, we insert the local holographic dielectric functions of \cref{sec:holo_dielectric} into the standard SPP dispersion \cref{eq:SPPnormalSol}, neglecting non-local effects and deviations from $\mu_m(\omega, \bm{q}) = 1$. The resulting dispersions for the RN model at $Q/T=20$ and $\tilde{e}=0.3,1,2$ are shown in \cref{fig:SPP_approxDisp}.

For small $\tilde{e}$, where the dielectric response remains approximately Drude-like, the dispersion resembles the conventional textbook result~\cite{maier_plasmonics_2007}. 
The lower branch is the SPP, initially following the light-line $\omega=ck$ before saturating at the surface plasmon frequency $\omega_\text{sp} = \omega^*(k \to \infty)$. 
In this non-retarded limit the mode becomes increasingly electrostatic and is commonly called simply the surface plasmon. At higher frequencies an intermediate regime emerges in which the mode becomes strongly radiative and heavily overdamped, losing the character of a well-defined propagating SPP. Beyond the plasma frequency, the continuation of the mode asymptotes toward a bulk plasmon-polariton-like dispersion.\footnote{In a lossless Drude model the propagating SPP branch strictly terminates at the surface-plasmon asymptote, and its continuation to higher frequencies does not describe a true bound surface mode. Here, however, $\varepsilon(\omega)$ has a substantial imaginary part, smoothing this transition into a continuous crossover.}

Larger $\tilde{e}$ changes this picture considerably. At $\tilde{e}=1$ there is a small uptick of the surface plasmon frequency relative to the plasma frequency, and at $\tilde{e}=2$ the surface plasmon mode appears to vanish completely. Alongside this there is also an increased imaginary part of $k$ for $\omega \gtrsim \omega_\text{p}$, suggesting that the bulk plasmon-polariton has increased damping, similar to the bulk plasmon in holographic models~\cite{gran_holographic_2018,mauri_screening_2019,romero-bermudez_anomalous_2019}.

In the next section we take the steps needed to formulate SPPs more consistently within a holographic model, by introducing a response function that behaves analogously to the density-density response function for bulk plasmons.
\subsection{Reflection coefficient as the response function}
\label{subsec:reflection_coeff}
Instead of solving for the exact SPP dispersion, imagine exciting an SPP by irradiating a sample with an electromagnetic wave in an experimental setting: consider an incoming wave from the vacuum $z>0$. We take all fields to carry the dependence $\exp(-i\omega t + i q_x x)$, where $q_x$ is the conserved in-plane momentum and is kept real throughout. Above the metal surface, the electric field is
\begin{equation}
    \begin{cases}
    \calE_x(z) &= \frac{q_z}{q} \lp \alpha e^{-iq_z z} - \varrho e^{i q_z z}\rp \\
    \calE_z(z) &= \frac{q_x}{q} \lp \alpha e^{-i q_z z} + \varrho e^{i q_z z}\rp
    \end{cases}
    \quad z \geq 0 ~,
    \label{eq:field_above}
\end{equation}
where $q^2 = q_x^2 + q_z^2 = (\omega/c)^2$ from the wave equation and we have introduced an amplitude $\alpha$ for the incoming wave, so that the reflection coefficient is $R=\varrho/\alpha$. The ansatz respects the source-free Maxwell equation $\nabla \cdot \bcalE=0$ in the vacuum above the surface. While all components of the wave vector would be real in a typical scattering experiment, $q_x > \omega/c$ can be realized via a grating on the surface or with a prism (Kretschmann coupling), so that $q_z \in \mathbb{C}$ and the field is confined, decaying away from the surface~\cite{maier_plasmonics_2007}.

Just as in the previous section, we let the fields in the metal carry the dependence $\exp(-i \omega t + i k x + i \lambda z)$. Continuity of $\calE_x$ across the interface implies $q_x=k$, and
\begin{equation}
    \calE_x(0^-)\overset{!}{=} \calE_x(0^+) = \frac{q_z}{q}(\alpha - \varrho) \,.
    \label{eq:alpha-rho}
\end{equation}
Likewise, continuity of $\calH_y$ across the interface, combined with the source-free Maxwell equation
\begin{equation}
   \nabla\times \bcalH = \frac{\partial \bcalD}{\partial t}\,,
    \label{eq:curlH=dtD}
\end{equation}
implies
\begin{equation}
   \calH_y(0^-) \overset{!}{=} \calH_y(0^+) = -\frac{\omega}{q}(\alpha + \varrho)\,,
    \label{eq:alpha+rho}
\end{equation}
valid in the absence of surface currents. \Cref{eq:alpha-rho,eq:alpha+rho} together determine the ratio $\varrho/\alpha$, which gives the reflection coefficient
\begin{equation}
    R \equiv \frac{\varrho}{\alpha} = \frac{q_z \mathcal{H}_y + \omega \mathcal{E}_x}{q_z \mathcal{H}_y - \omega \mathcal{E}_x}\,.
    \label{eq:reflection_coeff}
\end{equation}
The reflection coefficient plays the role of an experimentally accessible response function, analogous to the density-density correlator for bulk plasmons, with the poles of $R$ corresponding to the exact SPP dispersion~\cite{liebsch_electronic_1997}.

In the non-retarded limit $\omega \ll c k$, the SPP acquires an electrostatic character with ${\lambda = - i k}$~\cite{maier_plasmonics_2007} (the surface plasmon) in the textbook case, and the reflection coefficient turns into the surface response function~\cite{liebsch_electronic_1997}
\begin{align}
    R \xrightarrow{\omega \ll c k} g(\omega, k)
    &= \int_{-\infty}^{0} \int_{-\infty}^{0}\d z \d z' \chi^{tt}(\omega, k; z, z') e^{\abs{k}z} e^{\abs{k}z'}\,,
\end{align}
where $\chi^{tt}(\omega,k;z,z')$ is the density-density response function, Fourier transformed along the temporal and in-plane spatial directions --- closely related to the quantity measured in M-EELS experiments~\cite{husain_charge_2020,boyd_probing_2022}. Further taking the local limit $k \to 0$ (at odds with the previous limit), the surface response function reduces to an expression familiar from optics,
\begin{equation}
    g(\omega) \propto \frac{1}{\varepsilon(\omega) + \varepsilon_1}\,,
\end{equation}
carrying the same pole structure as the textbook SPP dispersion \cref{eq:SPPnormalSol}.
The comparison to $\chi^{tt}(\omega) \propto 1/\varepsilon(\omega)$ for bulk plasmons is also evident. 
The reflection coefficient thus acts as a generalized response function reducing to common experimental observables in certain limits, and is the object of study in the remainder of this paper. Importantly, for a holographic linear-response calculation, it is well-defined for arbitrary $\omega$ and $k$.

\subsection{Self-consistent solution}
\label{subsec:self_consistent}
Finally, we turn to a self-consistent computation of the reflection coefficient \cref{eq:reflection_coeff}. Rather than using the approximate solution \cref{eq:SPPnormalSol}, we solve Maxwell's equations directly in the strongly correlated medium to determine the perpendicular wave-vector component $\lambda(\omega,k)$. To this end we impose the dynamical boundary conditions of \cref{sec:dynamical_bcs} and set all sources $\tilde{s}_\alpha = 0$. For fixed $\omega$ and $k$, the discretized bulk equations of motion then take the form of a generalized eigenvalue problem,
\begin{equation}
    (\lambda^2 X + \lambda Y + Z) v = 0\,,
\end{equation}
whose solutions determine the allowed $\lambda(\omega,k)$ together with their bulk eigenfunctions $v$. From these we compute the polarization and magnetization via \cref{eq:PMdef}, giving access to all macroscopic fields in the system. %
To implement the finite speed of light, we use the interaction element \cref{eq:BC_finite_c} in the dynamical boundary conditions \cref{eq:modified_BC_pragmatic}, identify the boundary fields as
\begin{align}
    \mathcal{E}_x &= \lim _{r\to 0} e^{-1} \lp i \omega A_x + i k A_t\rp, \\
    \mathcal{B}_y &= \lim _{r\to 0} e^{-1} \lp i \lambda A_x - i k A_z\rp\,,
\end{align}
and form $\mathcal{H}_y = c^2 \mathcal{B}_y - \mathcal{M}_y$, in accordance with \cref{eq:maxwell_c}. 
The reflection coefficient \cref{eq:reflection_coeff} then follows for each eigenvalue $\lambda(\omega,k)$.
We emphasize that this is a non-trivial computation even in the absence of magnetization, where $\mathcal{H}_y = c^2\mathcal{B}_y$:
While one can normally freely fix the gauge field components in the boundary theory (fixing $\mathcal{E}_x$ and $\mathcal{H}_y = c^2\mathcal{B}_y$ in \cref{eq:reflection_coeff}), such an arbitrary field configuration will \textit{not} in general satisfy Maxwell's equations without an external source.
Further details on the numerical implementation are in \cref{app:pseudospectral}.

Among the allowed $\lambda(\omega,k)$, we find a single branch producing a pronounced resonant feature in the reflection coefficient that connects continuously to the approximate SPP branch found in the local analysis, and identify it as the physical surface plasmon polariton (see \cref{app:qnms} for further details on the selection criterion). 
The remaining branches are either pure-gauge solutions with vanishing magnetic field (which give $R=-1$ identically) or violate gauge constraints (\cref{app:pseudospectral}) by many orders of magnitude more than the physical branch (and are thus discarded on numerical grounds).
\begin{figure}[t]
    \centering
    \includegraphics{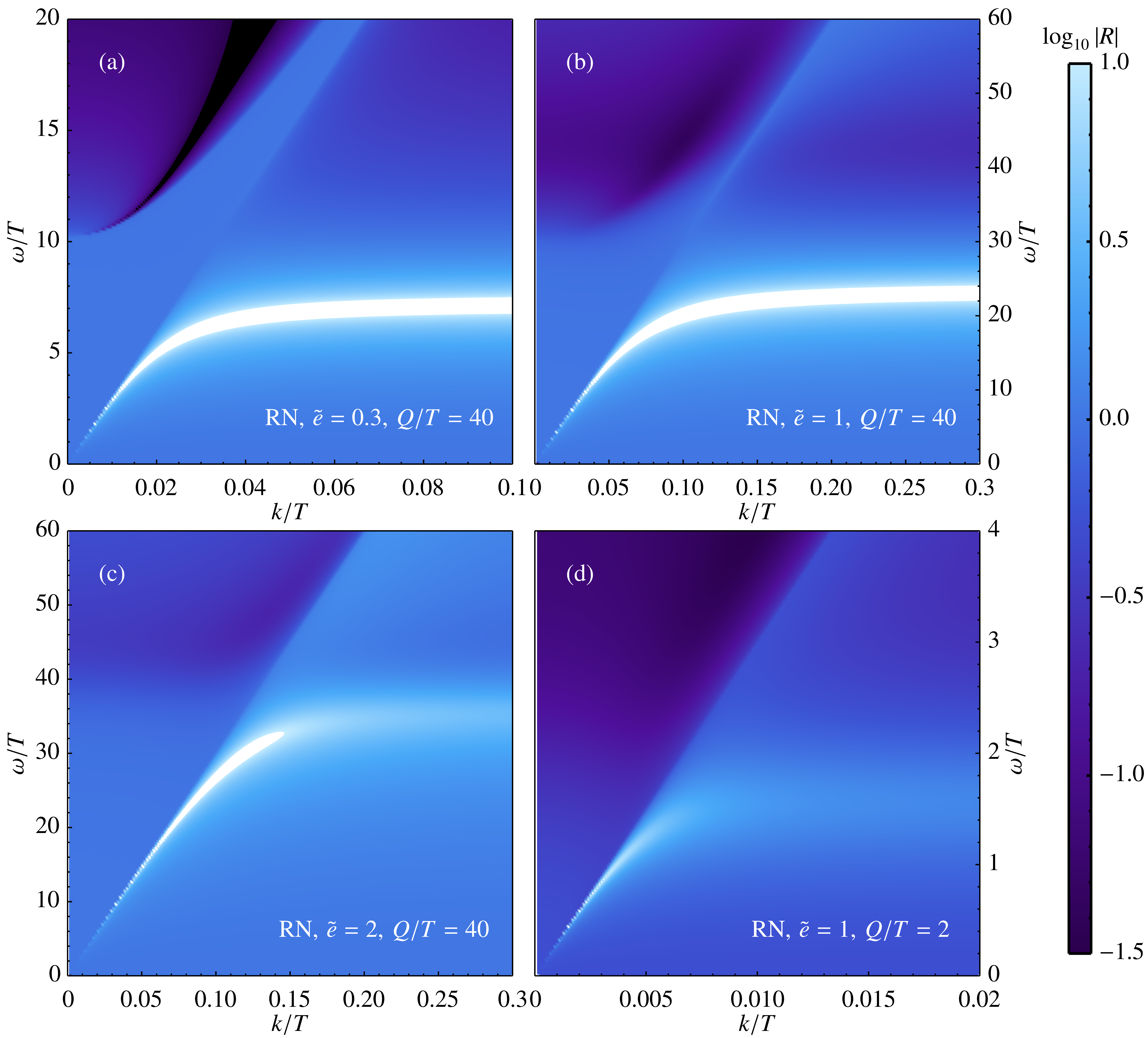}
    \caption{Density plots of $\log_{10} \abs{R(\omega,k)}$ for the Reissner-Nordstr{\"o}m model. Panels (a--c) correspond to $Q/T=40$ with $\tilde{e}=0.3,1,2$, respectively, while panel (d) shows $Q/T=2$ at $\tilde{e}=1$. In all panels, $c=300$. Values outside the colorbar range are clipped to black and white.
    }
    \label{fig:reflection_coeffs}
\end{figure}
\Cref{fig:reflection_coeffs} shows $\log_{10} \abs{R(\omega,k)}$ of the SPP branch, computed self-consistently for the RN model, where we have set $c=300$. Panels (a--c) correspond to the near-extremal geometry with $Q/T=40$ and $\tilde{e}=0.3,1,2$, and panel (d) shows the lower-density regime $Q/T=2$ at $\tilde{e}=1$.
At small $\tilde{e}$ (panel (a)), there is a pronounced resonant branch corresponding to the SPP, initially following the light-line before bending over into the non-retarded surface plasmon regime. The bulk plasmon-polariton branch appears as a zero rather than a pole. We interpret this as the incident wave coupling efficiently into a propagating mode inside the semi-infinite medium rather than being reflected. 
Increasing $\tilde{e}$ (panels (b) and (c)) broadens the surface mode and enhances the dissipative character of the response, just as for the bulk plasmon.
At sufficiently large $\tilde{e}$ the resonance ceases to appear as a sharply defined excitation, reflecting the increasingly incoherent electrodynamics of the holographic strange metal. Panel (d) shows that decreasing $Q/T$ similarly leads to a broader, more weakly defined surface mode, now at parametrically smaller frequencies, also mirroring the bulk plasmon behavior of \cref{sec:plasmon_modes}.

\begin{figure}[t]
    \centering
    \includegraphics{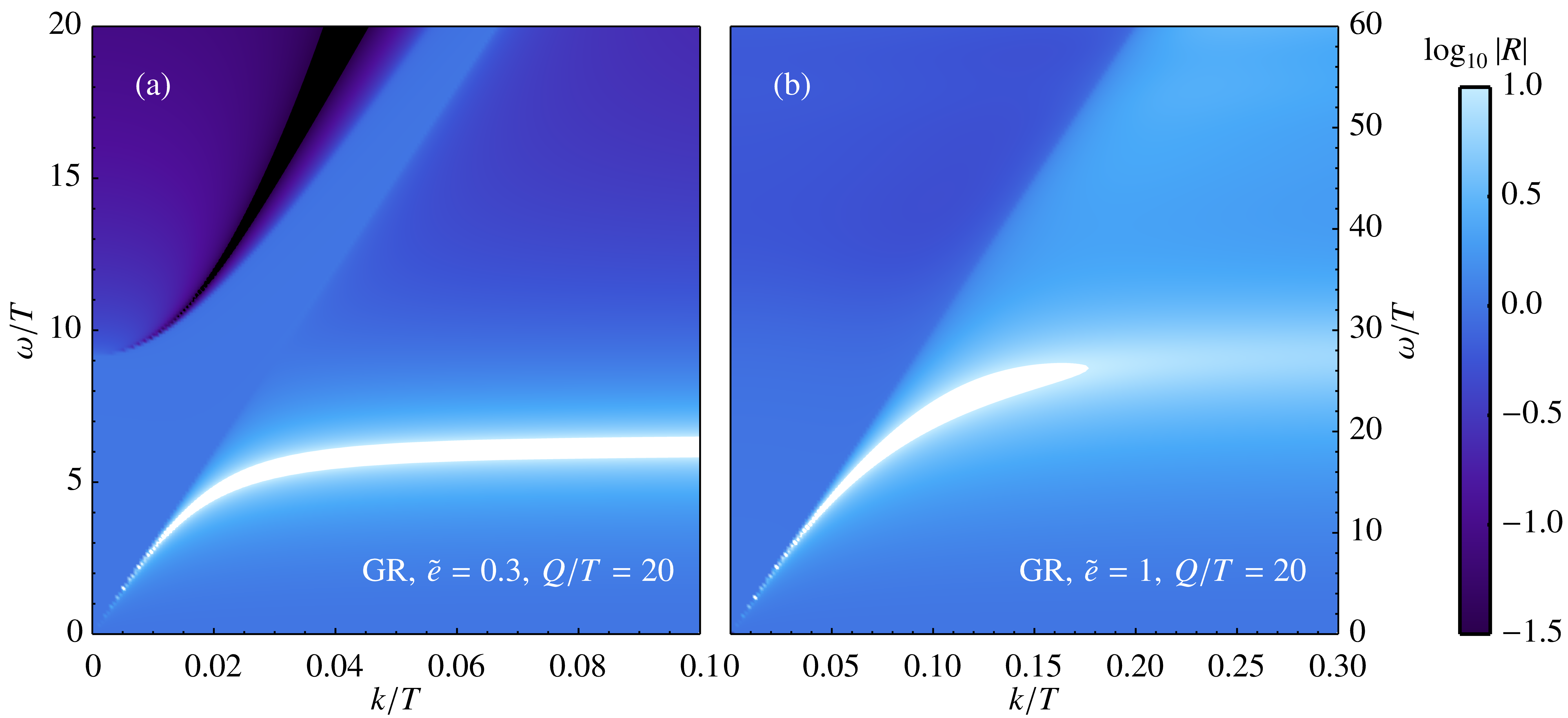}
    \caption{Density plots of $\log_{10}\abs{R(\omega,k)}$ for the Gubser-Rocha model at $Q/T=20$, with $c=300$, for \textbf{(a)} $\tilde e=0.3$ and \textbf{(b)} $\tilde e=1$. Values outside the colorbar range are clipped to black and white.}
    \label{fig:reflection_coeffs_GR}
\end{figure}

\Cref{fig:reflection_coeffs_GR} shows the same computation for the Gubser-Rocha model at $Q/T=20$. At small $\tilde e=0.3$ (panel (a)) it is qualitatively the same as the RN model.
However, already at $\tilde e=1$ (panel (b)) the surface mode is substantially broadened and 
the bulk polariton is no longer visible.
We conclude that the more pronounced incoherent nature of the Gubser-Rocha model, seen in the bulk plasmon (\cref{fig:omega_p_scaling}) and dielectric function (\cref{fig:dielectric_function}), indeed carries over to the surface response as well.

\subsection{Magnetic response}
\label{subsec:magnetic}
\begin{figure}[t]
    \centering
    \includegraphics{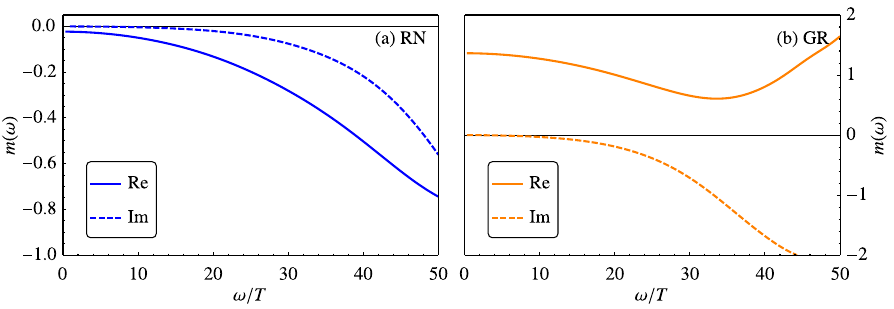}
    \caption{The reduced magnetic susceptibility $m(\omega)=\mathcal M_y/(\tilde e^2\mathcal B_y)$ on the physical SPP branch for \textbf{(a)} the Reissner-Nordstr{\"o}m and \textbf{(b)} Gubser-Rocha models.}
    \label{fig:susceptibility}
\end{figure}

The self-consistent solution also gives access to the magnetization. 
We define a reduced susceptibility $m(\omega,k)$ as $\mathcal M_y=\tilde e^2m(\omega,k)\,\mathcal B_y$, 
which is a property of the black-hole geometry alone, independent of the choice of $c$ or $\tilde{e}$.
It is a function of frequency only, $m(\omega,k) = m(\omega)$, in our scheme (see \cref{app:renormalization}), and is shown for both models in \cref{fig:susceptibility} along the physical SPP branch. 
While the static susceptibility $m(0)$ is small and negative for the RN model, 
it is positive for the Gubser-Rocha model.
The relative permeability
\begin{equation}
    \label{eq:relative_perm}
    \mu_m^{-1}(\omega)=1- \frac{\tilde{e}^2 m(\omega)}{c^2}\,,
\end{equation}
can therefore become negative. 
If this happens for the static permeability, it would suggest an instability of the homogeneous ground state itself.
However, \cref{eq:relative_perm} highlights that the magnetization enters the boundary Maxwell equations suppressed by $(c_B/c)^2$, just as the magnetic susceptibilities of conventional metals are of order $(v_F/c)^2$. 
Thus, it is only if the boundary speed of light were comparable to $c_B$ that the static permeability could change sign (in our scheme, this would require $c\lesssim1.2 c_B$ at $\tilde e=1$ and $Q/T=20$).

\section{Conclusion}
\label{sec:discussion}
In this paper we describe how to properly introduce dynamical electromagnetism in the boundary theories of holographic models, showing how to self-consistently introduce a coupling and how to obtain all macroscopic electromagnetic fields. 
This turns the holographic model from a source of correlation functions into a self-consistent model of an electromagnetic medium.
We then apply this framework to study surface plasmon polaritons in a strongly correlated system such as a strange metal. The surface response is captured at arbitrary frequency and in-plane momentum through the reflection coefficient $R$, where we find a pronounced SPP mode that evolves into a broad surface plasmon in the non-retarded limit. This mode becomes increasingly broad at larger $\tilde{e}$, just like the bulk plasmon.
We attribute this to the incoherent sector, since a larger $\tilde e$ increases the weight of $\sigma_\text{inc}$ in the dielectric function (\cref{subsec:coupling}), visible as the growth of $\Im\varepsilon$ in \cref{fig:dielectric_function}. 

With regard to the plasmon response measured in, e.g., M-EELS experiments in strange metals, we believe that our results are an important step toward formulating robust holographic predictions for the experimentally observed response, as was recently done in~\cite{van_den_eede_plasmons_2024} for multi-layered systems. Since the M-EELS response couples to both bulk and surface excitations, both types of collective mode must ultimately be incorporated to capture the full phenomenology. It would furthermore be interesting to extend the analysis to additional holographic strange metal models and to study how momentum relaxation, magnetic fields, or lattice effects modify the plasmonic response. Combining these ingredients within a fully self-consistent treatment of dynamical electromagnetism may provide a more realistic effective description of collective charge dynamics in strongly correlated strange metals.

Furthermore, while magnetic effects have previously been studied holographically using dyonic black brane backgrounds~\cite{hartnoll_theory_2007,donos_dc_2016}, such analyses are typically based on a fixed background magnetization. In contrast, the general expressions for the polarization and magnetization derived in \cref{eq:PMdef} give direct access to their dynamical fluctuations. Together with the self-consistent treatment of electromagnetism developed here, this opens the possibility of modeling a much broader class of strongly correlated electromagnetic systems within holography.

\acknowledgments
The authors would like to thank M.~Tornsö and T.~Zingg who contributed to an early part of this project. The authors would also like to thank P.~Apell, J.~Hofmann, P.~Tassin, Y.~Laplace, A.~Shankar and K.~Schalm for useful discussions. E.N.~acknowledges funding by the Area of Advance Nano at Chalmers University of Technology, 
and the French national research agency (project ANR-25-CE30-7621-01). U.G.~is funded by the KAW grant 2024.0129.
\appendix
\crefalias{section}{appsec}
\section{Backgrounds and thermodynamics}
\label{app:bg_sols}
This appendix contains the background RN and GR solutions to the equations of motion \cref{eq:bulk_EOM}, together with the thermodynamic properties of the boundary theories. The action \cref{eq:S} is supplemented with a host of boundary terms needed to regulate divergences and to obtain a well-defined boundary problem; see \cref{app:renormalization} for details.
The equations of motion are
\begin{align}
    G_{\mu\nu} &= \frac{Z(\phi)}{2}\lp F_{\mu\rho}\tensor{F}{_\nu^\rho}- \frac{1}{4}g_{\mu\nu}F^2 \rp + 12 \partial_\mu \phi \partial_\nu \phi - g_{\mu\nu}\lsb 6 (\partial \phi)^2 + V(\phi) \rsb \\
    &\nabla_\mu [Z(\phi)F^{\mu\nu}] = 0, \qquad 24 \Box \phi = V'(\phi) + \frac{Z'(\phi)}{4}F_{\mu\nu}F^{\mu\nu}.
    \label{eq:bulk_EOM}
\end{align}
where $G_{\mu\nu} = R_{\mu\nu}-R g_{\mu\nu} /2$ is the Einstein tensor.

We work in infalling Eddington-Finkelstein coordinates $(v, x,y,z,r)$, where $r \in [0, r_h]$ is an inverted radial coordinate such that the conformal boundary sits at $r=0$, and the time coordinate $v$ is related to the standard time coordinate as
\begin{equation}
    \d v = \d t - \frac{1}{f(r)}\d r~.
    \label{eq:EF_time}
\end{equation}
In these coordinates, and setting the AdS length scale $L=1$ throughout this appendix (so that all quantities below are implicitly measured in units of $L$), the background Reissner-Nordstr{\"o}m solution to \cref{eq:bulk_EOM} (for which $\phi=0, Z(0)=1$ and $V(0) = 2\Lambda$) takes the form
\begin{equation}
    A = \sqrt{2}Q(1-r^2) \d v, \quad  \d s^2 = \frac{1}{r^2}\lp - f(r) \d v^2 - 2 \d v \d r + \d\bm{x}^2 \rp,
    \label{eq:RN_background}
\end{equation}
where we have set the black hole horizon at $r_h = 1$. The emblackening factor is given by
\begin{equation}
    f(r) = 1 - M r^4 + \frac{2 Q^2}{3} r^6, \qq{where} M = 1+ \frac{2 Q^2}{3}.
\end{equation}
The Gubser-Rocha solution ($Z(\phi) = e^{4 \phi}$ and $V(\phi) = \frac{\Lambda}{6}\lp 8 e^{2\phi}+4 e^{-4 \phi} \rp$)\cite{gubser_peculiar_2010} reads
\begin{align}
        \d s^2 &= \frac{1}{r^2} \lsb - (1-r^2) U(r) \d v^2 + V(r) \d \bm{x}^2 -  \frac{2}{\sqrt{V(r)}} \d v \d r\rsb, \\
        A &= (1-r^2) a(r) \d v, \qquad \phi = \frac{1}{6}\log \lp 1 + Q^2 r^2\rp,
        \label{eq:GR_background}
\end{align}
where
\begin{align}
    U(r) &= \frac{1 + r^2+2Q^2r^4}{V(r)^2}, \qquad V(r) = (1+Q^2r^2)^{2/3}, \qquad
    a(r) &= \frac{\sqrt{2}Q}{1+Q^2 r^2}\,.
\end{align}
The emblackening factor entering \cref{eq:EF_time} is $f(r)=(1-r^2)U(r)\sqrt{V(r)}$.

Expressed in terms of the background parameter $Q$ and the horizon radius $r_h$, we have the background temperature, entropy density, energy density and (charge) density (in natural units, with $L=1$)
\begin{align}
    (\text{RN})&  &T& = \frac{3 - r_h^2 Q^2}{3 \pi r_h}, \, &s& = \frac{2 \pi}{\kappa^2r_h^3}, \, &\epsilon &= \frac{3 + 2 r_h^2 Q^2}{2 \kappa^2 r_h^4}, \, &\rho& = \frac{\sqrt{2} Q e}{\kappa^2 r_h^2}\,, \\
    (\text{GR})& \, &T& = \frac{1}{\pi r_h}, \, &s& = \frac{2\pi(1 + r_h^2 Q^2)}{\kappa^2 r_h^3},\, &\epsilon &= \frac{3(1 + r_h^2 Q^2)^2}{2 \kappa^2 r_h^4}, \, &\rho&  = \frac{\sqrt{2}Q e (1 + r_h^2 Q^2)}{\kappa^2 r_h^2}\,,
\end{align}
and the chemical potential is $\mu = \sqrt{2}Q/e$ for both models.
The pressure is always $P = \epsilon/3$ due to the conformal symmetry, such that $\epsilon + P = sT + \mu \rho$.\footnote{In AdS$_5$, unlike in AdS$_4$, the dilaton does not contribute to a finite trace of the stress tensor; see \cite{kim_holographic_2016,chagnet_quantization_2023}.}
Both models may therefore be tuned by the dimensionless ratio $Q/T$. The Gubser-Rocha model notably has an entropy density that scales linearly with temperature at small $T/Q$; $s= \frac{2 \pi^2}{\kappa^2}Q^2 \lsb \frac{T}{Q} + \mathcal{O} \lp\frac{T^3}{Q^3} \rp \rsb$.

\section{Holographic renormalization}
\label{app:renormalization}
We re-state the action in \cref{eq:S}:
\begin{equation}
     S = \frac{1}{2\kappa^2} \int \d^5x \, \sqrt{-g} \lsb R - \frac{Z(\phi)}{4}F_{\mu\nu}F^{\mu\nu} - 12 (\partial \phi)^2 - V(\phi)\rsb.
\end{equation}
The action must be supplemented by a handful of boundary terms: the Gibbons-Hawking-York boundary term \cite{gibbons_action_1977} to make the boundary variation problem well-defined, and a gravitational counterterm to cancel the divergence of the volume of AdS space,
\begin{equation}
    S_{GHY} + S_{\text{ct, Grav.}} = -\frac{1}{\kappa^2} \oint_{\partial \text{AdS}_5} \d^4 x \sqrt{- \gamma} (K + 3)\,.
\end{equation}
Here, $\gamma_{\alpha\beta}$ is the induced metric on the boundary and $K = \gamma^{\alpha\beta}K_{\alpha\beta}$ is the trace of the extrinsic curvature $K_{\alpha\beta} = \gamma_\alpha{}^\mu \gamma_\beta{}^\nu \nabla_\mu n_\nu$. As the boundary metric is flat, we need not include terms constructed from the boundary Ricci scalar and -tensor \cite{emparan_surface_1999}. The dilaton must formally be supplemented with the counterterm\footnote{The dilaton formally has two linearly independent solutions, one falling off as $r^2 \log r$. To remove the logarithmic divergence the partially integrated kinetic term contributes to the on-shell action, the counterterm below is sufficient as long as one considers solutions for which the amplitude of the logarithmic mode is zero, which is the case for the Gubser-Rocha solution.}
\begin{equation}
    S_{\phi^2} = \frac{1}{2\kappa^2}\oint \d^4 x \sqrt{-\gamma} \frac{\Lambda_\phi}{2} \phi^2 \,,
\end{equation}
with $\Lambda_\phi = -2$ \cite{kim_holographic_2016}. These counterterms suffice to make the on-shell action finite for both background solutions. Furthermore, the boundary stress tensor is automatically traceless for both the RN and GR background geometries, and we need not include a further double-trace deformation for the dilaton to make it so, unlike for the Gubser-Rocha model in AdS$_{4}$ \cite{chagnet_quantization_2023}.

To extract the boundary current from the fluctuations of the bulk gauge field, we must add another counterterm. The near-boundary expansion reads (the expansion of $A_r$ is fixed by the gauge choice)
\begin{equation}
    A_\alpha = a_\alpha^{(0)}(1  - i \omega r) + a_\alpha^{(1)} r^2 + \frac{1}{2} \tensor{B}{_\alpha^\beta} a_\beta^{(0)} r^2 \log r + \dots\,,
    \label{eq:bdy_exp}
\end{equation}
where
\begin{equation}
    \tensor{B}{_\alpha^\beta} = p_\alpha p^\beta - p^2 \tensor{\delta}{_\alpha^\beta}\,,
    \label{eq:B_def}
\end{equation}
and $p^\alpha = (\omega, \bm{q})$. The term linear in $r$ in \cref{eq:bdy_exp} is due to the choice of Eddington-Finkelstein coordinates.
To renormalize this logarithmic divergence, we add the boundary term
\begin{equation}
    S_{\text{ct, EM}} = \frac{\lp \log r + g \rp}{2\kappa^2} \oint_{\partial \text{AdS}_5} \d^4 x \sqrt{- \gamma} \,\frac{Z(\phi)}{4}F_{\mu\nu}F^{\mu\nu}\,.
    \label{eq:ct_EM}
\end{equation}
Choosing the scheme $g = 1/2$ recovers the canonical identification $\langle \mathcal{J}_\alpha \rangle \sim a_\alpha^{(1)}$, since this removes the contribution of the term proportional to $\tensor{B}{_\alpha^\beta}$ in \cref{eq:bdy_exp} when evaluating the current with \cref{eq:J_bulk}. This counterterm does not affect the background thermodynamic quantities. The same renormalization choice was used in Ref.~\cite{amariti_holographic_2011} to ensure $\varepsilon(\omega) \to 1$ at large frequencies for a weakly-coupled boundary theory.\footnote{However, as seen in \cref{sec:holo_dielectric}, $\varepsilon(\omega)$ eventually decreases as $\omega \to \infty$ --- most appreciably at large $\tilde e$ --- as a consequence of the UV scaling of the current correlator.}
Another choice of the finite part of the counterterm leads to a shifted boundary current that is still conserved, with the total charge unchanged \cite{dewolfe_generalized_2021}.

As the counterterm renormalizes the boundary current $\mathcal{J}^\alpha$, it follows from \cref{eq:JPM} that it also renormalizes the polarization and magnetization. Rewriting the counterterm as $F_{\mu\nu}F^{\mu\nu} = 2 (B^2-E^2)$ gives
\begin{align}
    \calP^i_{\text{ren}} &\equiv \vdv{S^*}{\calE_i} = \calP^i - \lp g + \log r\rp \calE^i \,,\\
    \calM^i_{\text{ren}} &\equiv \vdv{S^*}{\calB_i} = \calM^i + \lp g + \log r\rp \calB^i\,,
    \label{eq:PM_ren}
\end{align}
with $\mathcal{P}^i, \mathcal{M}^i$ defined as in \cref{eq:PMdef}.
To numerically implement this renormalization for the polarization and magnetization, we rewrite the integrands in \cref{eq:PMdef} as
\begin{equation}
    \int \d r \frac{F(r)}{r} = \int \d r \frac{F(r) - F(0)}{r} + \lim_{r \to 0} F(0) \log r\,,
\end{equation}
where $F(r)/r$ is the general form of the integrands, for a smooth function $F(r)$ with $F(r \to 0) = \text{const}$. The first term is then numerically finite near the boundary, and the logarithmic term cancels the logarithmic part of the counterterm in \cref{eq:PM_ren}.

The radial integrals in \cref{eq:PMdef} depend on which time is held fixed. In EF coordinates the perturbations of the bulk fields carry phase factors $e^{-i\omega v}$, automatically implementing infalling boundary conditions, while in the boundary theory we are interested in perturbations $e^{-i\omega t}$. 
Since $v\to t$ as $r\to0$, the boundary values are unaffected, but not the integrands.
We choose to evaluate them at fixed $t$, i.e., by multiplying the EF integrands by $e^{i\omega\int f^{-1}}$.\footnote{Integrating at fixed $v$ instead gives a different split with $(\Delta\bm P,\Delta\bm M)=(\nabla\times\bm G,-\partial_t\bm G)$ for some $\bm G(r)$. This leaves the current, the optical $\varepsilon(\omega)$ and the static $m(0)$ unchanged, but not the finite-frequency $m(\omega)$ or $\varepsilon_T$ at $\mathcal{O}(q^2)$ (the momentum independence of $\varepsilon_T$ found in \cref{sec:holo_dielectric} thus holds for the fixed-$t$ split). 
This reflects the fact that the decomposition of a current into polarization and magnetization is not unique in a spatially dispersive medium at finite frequency~\cite{jackson1999classical}.} 
In this slicing the integrand of $M^i$ is integrable up to the horizon, whereas that of $P^i$ diverges there as $1/f$. \Cref{eq:JPM_bulk} is therefore in practice imposed close to the horizon.

\section{Pseudospectral algorithm}
\label{app:pseudospectral}
This appendix lists the details of the pseudospectral algorithm used to solve the bulk equations of motion numerically. A complete reference on pseudospectral methods can be found in \cite{boyd_chebyshev_2001}.

We perturb the fields around the backgrounds \cref{eq:RN_background,eq:GR_background} as
\begin{equation}
    g_{\mu\nu} \to g_{\mu\nu} + \frac{1}{r^2}\delta g_{\mu\nu}, \quad A_\mu \to A_\mu + \delta A_\mu , \quad (\phi \to \phi + \delta \phi)
\end{equation}
and linearize the equations of motion. Due to gauge invariance, the equations of motion are under-determined, which must be remedied by gauge fixing: we impose de Donder and Lorenz gauges,
\begin{equation}
    \tau_\mu = \nabla^\nu \lp \delta g_{\mu\nu} - \frac{1}{2}g_{\mu\nu}\delta \tensor{g}{_\rho^\rho}\rp = 0\,, \quad \vartheta = \nabla^\mu \delta A_\mu = 0\,,
    \label{eq:deDonder}
\end{equation}
implemented using the `de Turck trick'~\cite{rangamani_spatial_2015}, i.e., by modifying the linearized equations as
\begin{align}
    \delta G_{\mu\nu}&\to \delta G_{\mu\nu} - \nabla_{(\mu}\tau_{\nu )}\,, \\
    \delta (\nabla_\mu F^{\mu\nu}) &\to \delta (\nabla_\mu F^{\mu\nu}) +
    \nabla^{\nu}\vartheta\,.
\end{align}
Taking the fluctuations to be of the form
\begin{align}
    \delta g_{\mu\nu} &= \delta g_{\mu\nu}(r) e^{i p_\rho x^\rho}\,, \quad \delta A_\mu = \delta A_\mu (r) e^{i p_\rho x^\rho}\,, \quad \delta \phi = \delta \phi (r) e^{i p_\rho x^\rho}\,,
\end{align}
where $p_\mu = (-\omega, \bm{q},0)$, the fluctuations in the TM and TE sectors decouple. We are left with 15 (16) coupled second order ODEs in the TM sector for the RN (GR) model, for the $n_f = 15 \, (n_f = 16)$ fields
\begin{align}
   \Phi_{i} = \big\{ \delta A_v, &\delta A_x, \delta A_z, \delta A_r, \delta g_{vv}, \delta g_{vx},\delta g_{vz}, \delta g_{vr}, \\
    &\delta g_{xx},\delta g_{xz},\delta g_{xr},
   \delta g_{yy}, \delta g_{zz},\delta g_{zr},\delta g_{rr}, (\delta \phi)\big\}\,.
\end{align}
To implement the renormalization of \cref{app:renormalization} numerically, we perform a field redefinition
\begin{equation}
    \delta A_\alpha \to \delta A_\alpha - \frac{1}{2} \tensor{B}{_\alpha^\beta} \delta A_\beta \log r\,,
    \label{eq:field_redef}
\end{equation}
where $\tensor{B}{_\alpha^\beta}$ is defined in \cref{eq:B_def}. The shift of the radial component, $\delta A_r$, is fixed by the Lorenz gauge condition.

The set of coupled differential equations takes the form of a boundary value problem,
\begin{align}
    \hat{\calL}\Phi = \lsb \alpha_{ij}(r) \partial_r^2 + \beta_{ij}(r) \partial_r + \gamma_{ij}(r)\rsb \Phi_i = 0\,, \\
    \text{with b.c.'s}\quad \begin{cases}
        \Phi_i(r = 0) &= \dots \\
         \Phi_i(r = 1) &= \dots
    \end{cases}
\end{align}
where $\alpha_{ij}, \beta_{ij}$ and $\gamma_{ij}$ are coefficient matrices depending on the background solution (i.e., parametrically on $Q/T$). The pseudospectral differentiation matrices are defined on a (modified) Chebyshev-Lobatto grid,
\begin{equation}
    r_\ell = \frac{1}{2}\lp 1 - \cos \lsb \pi \frac{\ell - 1}{N -1}\rsb\rp, \quad \ell = 1, \dots ,N
\end{equation}
running from the conformal boundary at $r_1 = 0$ to the horizon at $r_N = 1$. The derivative operators are discretized to dense matrices $D_{mn}$, turning the coupled differential equations into a matrix problem
\begin{equation}
    \Tilde{L}_{pq}\phi_q = \lp D_{mn}^2 \otimes \alpha_{ij} + D_{mn}\otimes \beta_{ij} + \delta_{mn}\otimes \gamma_{ij}\rp \phi_q = 0 \,,
    \label{eq:matrix_problem}
\end{equation}
where $\otimes$ denotes the Kronecker product and the indices of $\phi_q$ and $\Tilde{L}_{pq}$ are compounded as $q = 1,\dots, (n_f \times  N)$. To impose the boundary conditions, the $n_f$ first and last rows of $\Tilde{L}_{pq}$ are modified, corresponding to $r_1 = 0$ and $r_N = 1$. Since we work in ingoing Eddington-Finkelstein coordinates, the boundary conditions at the horizon are automatically satisfied. The boundary conditions at the conformal boundary are decomposed similarly to \cref{eq:matrix_problem} and replace the $n_f$ first rows of $\Tilde{L}_{pq}$, giving the linear problem
\begin{equation}
    L_{pq}\phi_q = 0 \,,
    \label{eq:PS_matrix_equation}
\end{equation}
In this pseudospectral approach, the field values at the gridpoints are simply
\begin{equation}
    \Phi_{i}(r_\ell) = \phi_{n_f (\ell-1)+i}\,.
\end{equation}
\Cref{fig:reflection_coeffs,fig:reflection_coeffs_GR} in the main text were computed with $N=40$--$60$ grid points, and we have checked that the reflection coefficients are visibly unchanged under variations of $N$, including smaller values.
\subsection{Quasinormal modes}
\label{app:qnms}
To determine the wave-vector component perpendicular to the surface, $\lambda$, we seek $\lambda(\omega, k)$ for given $\omega,k$ satisfying all dynamical boundary conditions. We re-write the pseudospectral matrix problem \cref{eq:PS_matrix_equation} as
\begin{equation}
    L \phi = 0 \implies (\lambda^2 X + \lambda Y + Z) \phi = 0\,,
    \label{eq:gen_quad_eigval_problem}
\end{equation}
a generalized quadratic eigenvalue problem for a set of quasinormal modes $\{\lambda(\omega,k)\}$. The field redefinition \cref{eq:field_redef}, introduced to handle the logarithmic divergence in the gauge sector at the boundary, induces cubic and quartic terms in $\lambda$ for the $(v,x,z)$-components of the gauge field. We therefore introduce three auxiliary fields, $\delta A_v^\lambda, \delta A_x^\lambda$ and $\delta A_z^\lambda$, with the additional equations
\begin{equation}
    \lambda^2 \delta A_{\mu} - \delta A_\mu^\lambda = 0\,, \quad \mu = \{v,x,z\}\,,
\end{equation}
which brings the matrix problem to the form of \cref{eq:gen_quad_eigval_problem}.
We solve for the quasinormal modes using the \texttt{PEP} routine in the SLEPc package \cite{slepc-pep,slepc-toms}, which extends the functionality of PETSc \cite{petsc-efficient,petsc-user-ref} to eigenvalue problems.

Among the eigenvalues at given $(\omega,k)$ we select the physical branch as the one with non-vanishing magnetic field and the smallest violation of the de~Donder and Lorenz constraints \cref{eq:deDonder}.
The remaining branches are pure gauge ($\mathcal B_y=0$, $R=-1$) or violate the constraints by several orders of magnitude more. 
As a check of the dynamical boundary conditions we also extract the boundary current $\mathcal J_\alpha$ on each eigenvector. The boundary Amp\`ere law with this current holds to relative accuracy of $10^{-7}$--$10^{-4}$.

In order to obtain the plasma frequency $\omega_\text{p}$ shown in \cref{fig:omega_p_scaling}, we set $\bm{q} = 0$, which decouples a sector containing $\{\delta A_x, \delta g_{vx}, \delta g_{xr}\}$ for both the RN and GR models. The linearized equations of motion (subject to a mixed boundary condition for $\delta A_x$) can then be re-cast as a generalized eigenvalue problem in $\omega$, solved numerically as described above.

\bibliographystyle{JHEP}
\bibliography{references.bib}

\end{document}